\documentclass[a4paper,10pt,twocolumn]{article}
\usepackage[T1]{fontenc}
\usepackage{amsmath,amssymb,amsthm}
\usepackage[sc]{mathpazo}

\usepackage{booktabs,enumitem,microtype,graphicx,tikz}
\usetikzlibrary{arrows.meta,positioning,calc,decorations.pathreplacing}
\usepackage[a4paper,left=14.8mm,right=14.8mm,top=18.2mm,bottom=17.7mm,headheight=13pt,headsep=9.5pt,footskip=22pt]{geometry}
\usepackage{fancyhdr,titlesec,balance}
\usepackage[font=footnotesize,labelfont=bf,labelsep=period,skip=4pt]{caption}
\usepackage[hidelinks,hypertexnames=false,pdfauthor={Leszek G\k{a}sieniec},pdftitle={Nearly Linear Deterministic Gossiping in Directed Radio Networks}]{hyperref}
\usepackage{bookmark}
\titleformat{\section}{\normalfont\bfseries\large}{\thesection.}{.48em}{}
\titleformat{\subsection}{\normalfont\bfseries\normalsize}{\thesubsection}{.6em}{}
\titlespacing*{\section}{0pt}{10pt plus 2pt minus 1pt}{4pt}
\titlespacing*{\subsection}{0pt}{8pt plus 2pt minus 1pt}{3pt}
\newtheoremstyle{result}{5pt plus 2pt minus 1pt}{5pt plus 2pt minus 1pt}{\itshape}{0pt}{\bfseries}{.}{.45em}{\thmname{#1}\thmnumber{ #2}\thmnote{ \normalfont(#3)}}
\theoremstyle{result}
\newtheorem{theorem}{Theorem}[section]
\newtheorem{lemma}[theorem]{Lemma}
\newtheorem{proposition}[theorem]{Proposition}
\newtheorem{corollary}[theorem]{Corollary}
\renewenvironment{proof}[1][Proof]{\par\pushQED{\qed}\normalfont\smallskip\noindent{\itshape #1.}\enspace\ignorespaces}{\popQED\par\smallskip\ignorespacesafterend}
\newcommand{\stage}[1]{\par\smallskip\noindent\textbf{#1.}\enspace\ignorespaces}
\newcommand{\ceil}[1]{\lceil #1\rceil}
\newcommand{\floor}[1]{\lfloor #1\rfloor}
\newcommand{\reach}{\rightsquigarrow}
\newcommand{\scc}{\operatorname{SCC}}
\newcommand{\doi}[1]{\href{https://doi.org/#1}{doi:\nolinkurl{#1}}}
\newcommand{\arx}[1]{\href{https://arxiv.org/abs/#1}{arXiv:\nolinkurl{#1}}}
\newcommand{\fig}[1]{Fig.~\ref{fig:#1}}
\newcounter{protocol}[section]
\renewcommand{\theprotocol}{\thesection.\arabic{protocol}}
\newenvironment{algo}[1]{\par\medskip\noindent\begin{minipage}{\linewidth}\small\hrule height .6pt\vspace{4pt}\refstepcounter{protocol}\noindent\textbf{Algorithm \theprotocol}\enspace\textit{#1}\par\vspace{3pt}\hrule height .3pt\begin{enumerate}[label=\arabic*.,leftmargin=1.52em,itemsep=1.6pt,topsep=3pt]}{\end{enumerate}\vspace{1pt}\hrule height .5pt\end{minipage}\par\medskip}
\setlist{topsep=3pt,itemsep=2pt,parsep=0pt,leftmargin=1.45em}
\tikzset{v/.style={circle,draw,minimum size=5.8mm,inner sep=.9pt,fill=white},
  marked/.style={v,fill=black!15,thick},arr/.style={-{Stealth[length=1.7mm]},semithick},
  strong/.style={-{Stealth[length=1.95mm]},line width=1pt},
  box/.style={draw,rounded corners=2pt,align=center,inner sep=4pt},
  lab/.style={font=\footnotesize,align=center},panel/.style={font=\small\bfseries,align=center}}
\title{Nearly Linear Deterministic Gossiping in Directed Radio Networks}
\author{Leszek G\k{a}sieniec}
\date{}
\renewenvironment{abstract}{\par\small\noindent\textbf{Abstract.}\enspace\ignorespaces}{\par}
\begin{document}
\twocolumn[{
\centering
{\fontsize{19}{22}\selectfont\bfseries Nearly Linear Deterministic Gossiping\\in Directed Radio Networks\par}
\vspace{6pt}
{\large Leszek G\k{a}sieniec\par}
{\small University of Liverpool, UK\par}
\vspace{7pt}
\begin{minipage}{.96\textwidth}
\hrule height .45pt\vspace{5pt}
\begin{abstract}
In radio gossiping, each of $n$ stations has a message to deliver to all the others. For strongly connected directed networks of unknown topology, Qin Xin~\cite{xn} gave a deterministic $n^{1+o(1)}$-round algorithm for polynomially bounded labels. For distinct labels from a range of size $O(n)$, we improve Xin's explicit upper bound to $O(n\log^4 n)$ rounds, reducing the overhead over linear time to a polylogarithmic factor. Stations start together, know $n$ and the label range, and use unrestricted packets and local computation. There is no collision detection or sender feedback. By a common deadline every station learns all the messages and the labelled graph. The algorithm builds two directed spanning trees by merging groups of stations. It doubles a size threshold while ensuring that every cycle between groups meets a group of at least that size.
\end{abstract}
\vspace{5pt}\hrule height .45pt
\end{minipage}
\vspace{6pt}
}]
\thispagestyle{plain}

\section{Introduction}\label{sec:intro}
When all stations know the topology of a strongly connected network, gossiping takes at most $2n-2$ rounds. Choose a root, gather all messages on a spanning tree directed towards it, then distribute the collection on a spanning tree directed away from it. One transmission per tree arc suffices. In an unknown directed network even the first step is difficult. After giving every possible label a turn to transmit, a station knows all its incoming neighbours. It may still be unable to name a single outgoing neighbour to which it could send its message.

For many years the general deterministic upper bound was $\widetilde O(n^{4/3})$~\cite{grx}. For distinct labels in $[N]$ with $n\le N\le n^{O(1)}$, Xin~\cite[version~2, Theorem~1.1, p.~1]{xn} obtains
\[
         O\bigl(n\log^2 n\,\log\log n\cdot 2^{2\sqrt{\log n}}\bigr)
\]
rounds. His model has the same simultaneous start, knowledge of $n,N$, reception rule and unrestricted packets as ours. Both protocols recover the labelled graph as well as all messages.

Our improvement concerns the overhead when $N=O(n)$. Even for $N=n$, the factor $2^{2\sqrt{\log n}}$ in the stated bound grows faster than every fixed power of $\log n$. We reduce the overhead to $O(\log^4 n)$. In version~1 Xin asks whether $n\,\mathrm{polylog}\,n$ rounds suffice. In version~2 he asks more specifically whether learning larger neighbourhoods can bring the cost of schedule selection within this bound~\cite[Section~8, p.~15 in both versions]{xn}. We attain this time scale for linear labels by a different method. The question for polynomial labels remains open.

\stage{Model}
The network is a fixed simple loopless directed graph $G=(V,E)$ on $n$ stations. Opposite arcs are allowed. An adversary chooses the graph, distinct labels in $[N]=\{1,\ldots,N\}$ and a finite message for each station. The stations start together. Each knows only $n,N$, its own label and its message. No station is given a neighbourhood, a degree or the set of labels in use. We identify stations with their labels.

In a synchronous round a station transmits a finite packet to all its outgoing neighbours or listens. A listener hears a packet and the sender's label exactly when one incoming neighbour transmits. It hears the same blank symbol in all other cases. A transmitter receives nothing. Decisions depend on the initial information, the round and local history. Packet length, memory and finite local computation are unrestricted. We count radio rounds. Write $\log=\log_2$, $L=\ceil{\log(2N)}$, and use $\widetilde O$ to suppress powers of $\log n$.

\begin{theorem}[Deterministic gossiping]\label{thm:main}
In every strongly connected directed radio network of unknown topology with $n\ge2$ stations and $n\le N=O(n)$, the stations can deterministically learn all labelled messages and the entire labelled graph in $O(n\log^4 n)$ rounds in the model above. They halt together at a round determined by $n$ and $N$.
\end{theorem}

On a directed cycle a message must traverse $n-1$ arcs to reach the preceding station. Thus the worst-case times for deterministic gossiping and broadcasting agree up to a polylogarithmic factor for these labels. Preparing the public transmission tables may take exponential local computation. For $n=1$ the output is local.

\subsection{How to find the two trees}
We leave the original messages at their sources until the last exchange. Instead, stations forward records of their own labels. When a record comes back to its source, all stations on its route can reach one another. We use such returns to build \emph{groups}. Each member of a group knows its membership and two directed spanning trees on it, one towards a common root and one away. A record can now return to any member of the group from which it started.

\begin{figure*}[!t]\centering
\begin{tikzpicture}[scale=.94,font=\small,bi/.style={semithick,{Stealth[length=1.55mm]}-{Stealth[length=1.55mm]}}]
\node[panel] at (0,2.46) {One return};
\node[panel] at (5.4,2.46) {At threshold $s=2$};
\node[panel] at (10.8,2.46) {After the iteration};
\node[marked] (c) at (0,0) {$c$};
\node[marked] (a) at (0,1.58) {$a$};
\draw[bi,line width=1.15pt] (c)--(a);
\foreach \name/\pos/\ang in {b/18/45,d/-54/-45,e/-126/-135,f/162/135}{
 \node[v] (l\name) at (\pos:1.62) {$\name$};
 \draw[bi] (c)--(l\name);
}
\draw[rounded corners=6pt,dashed,fill=black!4] (3.42,-1.95) rectangle (7.38,1.95);
\node[box,rounded corners=9pt,fill=black!18] (ca) at (5.4,0) {$c,a$};
\foreach \name/\ang in {b/45,d/-45,e/-135,f/135}{
 \node[v] (u\name) at ($(ca.center)+(\ang:1.82)$) {$\name$};
 \draw[bi](ca)--(u\name);
}
\draw[strong] (2.04,0)--(3.14,0);
\draw[strong] (7.65,0)--(8.75,0);
\node[box,fill=black!11,minimum height=1.33cm,rounded corners=10pt] at (10.8,0){$\{a,b,c,d,e,f\}$\\one group};
\node[lab] at (0,-2.37) {Two of six stations};
\node[lab] at (5.4,-2.37) {One region};
\node[lab] at (10.8,-2.37) {Two spanning trees};
\end{tikzpicture}
\caption{One return can account for just two stations of a bidirected star. At $s=2$ the group $\{c,a\}$ can include all four remaining leaves in its region.}\label{fig:star}\end{figure*}
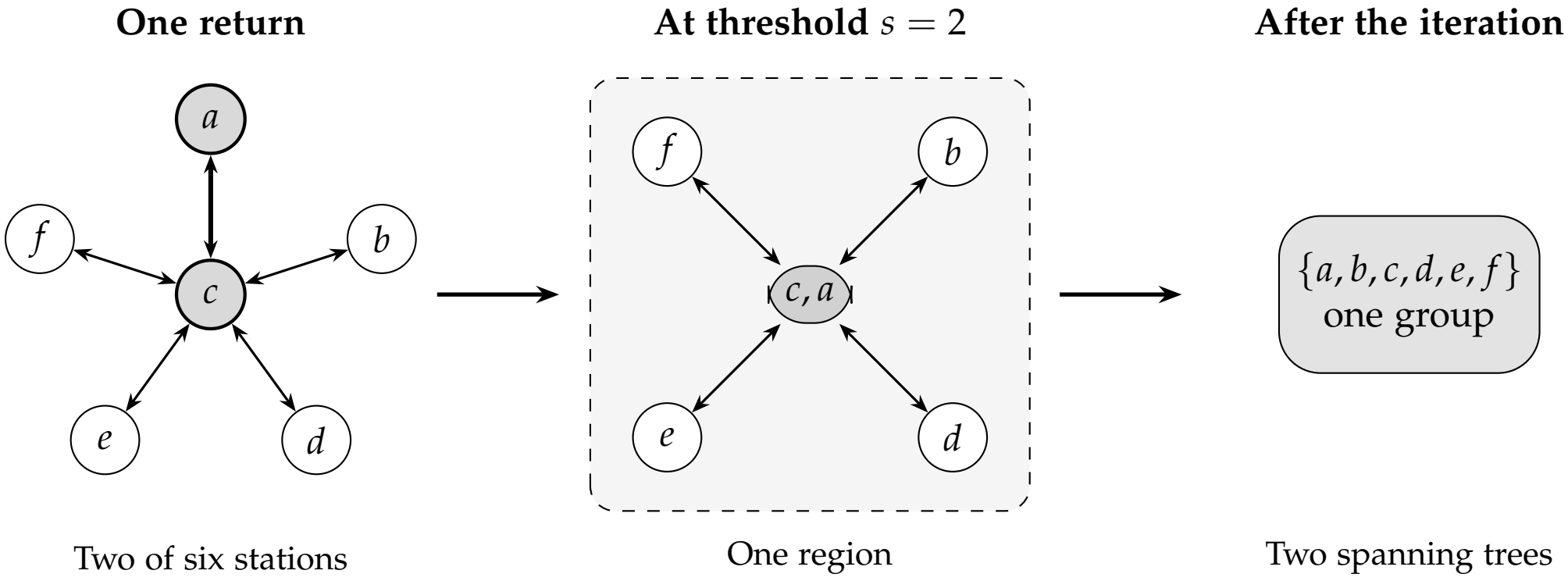

\stage{Doubling a threshold}
Consider a star with arcs in both directions. A trip from the centre to one leaf and back meets every cycle. Contracting just that trip removes one leaf, and the same problem persists. Yet every other leaf can return to the centre without passing through another large group (\fig{star}).
We double a threshold $s$ while ensuring that every cycle between groups meets a group of size at least $s$. The smaller groups form an acyclic graph. By forwarding records through it, each large group $A$ finds all small groups on walks from $A$ back to $A$ that avoid other large groups. Together with $A$ these form its \emph{region}.

Intersecting regions can already be merged and set aside. After contracting the others, every remaining cycle visits at least two large groups. Every return in the resulting quotient therefore joins at least $2s$ stations.

\stage{Controlling interference}
How can the small groups forward records without knowing a topological order? In a slot assigned to a label, only groups that have already learnt that label may transmit. If the source can reach the owner of that label, it can also reach every group allowed to transmit. We show that successive relays have enough such labels in common for a single public schedule to serve every source.

\stage{Finding returns}
A group on a cycle must keep forwarding records until a return has been found somewhere on the cycle. A group off the cycle may hear nothing at all. We let stations remain active on evidence of recent transmissions from other groups. Following this evidence backwards gives a sequence of earlier senders. If a group occurs twice, a record has already returned. A counting argument bounds the total delay along a suitably chosen sequence of distinct groups.

\stage{Learning outgoing arcs}
A station that receives its own group's record knows the whole route. The stations that forwarded the record may know very little of it. We repeat the same send and listen decisions, starting with the complete description of the route. Every sender on it receives the description in time to read off its outgoing arc. This works for all the recorded routes at once, even when many of them meet at the same station.

\stage{Where short labels help}
One pass through the possible labels costs only $N$ rounds. A station that has finished reporting to its parent can give the parent its future turns. On a path along which each report makes the next station ready, the number of available turns at least doubles during each unfinished pass. This allows the stations to gather information rapidly on trees whose vertices initially know only their parents.

Section~\ref{sec:reduction} reduces gossiping to three tasks. Sections~\ref{sec:dag}--\ref{sec:merge} solve them. Section~\ref{sec:cost} gives the end-to-end bound and extends the result to arbitrary digraphs (Corollary~\ref{cor:anc}).

\subsection{Relation to earlier work}\label{sec:related}
The cost of gossiping depends on whether a contact is two-way, how concurrent transmissions interact and how much information a packet carries. The surveys of Hedetniemi, Hedetniemi and Liestman~\cite{hhl} and G\k{a}sieniec~\cite{survey} discuss these distinctions. Here a bound with high probability has failure probability at most $n^{-\Omega(1)}$.

\stage{Calls and rounds}
In telephone gossiping each call exchanges all information held by its endpoints. On a complete graph the minimum is $2n-4$ calls for $n\ge4$~\cite{bs}. In the random phone call model each participant calls a random partner and can receive several calls. Karp et al.~\cite{karp} spread one rumour in $O(\log n)$ rounds with $O(n\log\log n)$ transmissions. When every vertex of an undirected graph of diameter $D$ selects an incident edge for two-way exchange, Haeupler~\cite{haeupler} gives deterministic gossiping in $O(D\log n+\log^2 n)$ rounds. In a bidirected radio star of diameter two, the centre needs at least $n-1$ listening rounds.

Dynamic networks illustrate another constraint. Suppose that each station broadcasts one token and a fully informed adversary then chooses a connected graph for the round. All neighbours hear the token. When each of $k\le n$ tokens initially has a single holder, Dutta et al.~\cite[Theorem~1(a)]{dutta} prove an $\Omega(nk/\log n+n)$ lower bound even for randomised token forwarding. Our algorithm combines records freely and uses the fixed topology to reproduce earlier receptions.

\begin{table*}[!t]\centering\small
\caption{Deterministic gossiping in strongly connected directed radio networks of unknown topology with unrestricted packets. Here $m$ counts arcs. A linear range has $N=O(n)$ and need not be fully occupied. A polynomial range allows $N=n^{O(1)}$.}\label{tab:bounds}
\setlength{\tabcolsep}{3pt}
\renewcommand{\arraystretch}{1.13}
\begin{tabular*}{\linewidth}{@{\extracolsep{\fill}}lll@{}}
\toprule
Source & Labels or extra information & Round bound\\\midrule
Chrobak et al.~\cite{cgr} & $[n]$ & $O(n^{3/2}\log^2 n)$\\
Xu~\cite{xu} & $[n]$ & $O(n^{3/2})$\\
G\k{a}sieniec et al.~\cite{grx} & Polynomial & $\widetilde O(n^{4/3})$\\
Wu and Chrobak~\cite{wc} & Linear, arc bound given & $\widetilde O((mn)^{3/5})$\\
Xin~\cite{xs} & Polynomial & $\widetilde O(\min\{n^{4/3},(mn)^{3/5}\})$\\
Xin~\cite{xa} & Polynomial & $\widetilde O(\min\{n^{4/3},n^{4/5}m^{2/5}\})$\\
Xin~\cite[Thm.~1.1]{xn} & Polynomial & $O(n\log^2 n\,\log\log n\cdot 2^{2\sqrt{\log n}})$\\
\midrule\textbf{Theorem~\ref{thm:main}} & Linear & $\boldsymbol{O(n\log^4 n)}$\\
\bottomrule
\end{tabular*}
\end{table*}
\stage{Radio broadcast}
For one broadcast any informed neighbour can supply the right information. The \emph{Decay} procedure of Bar-Yehuda, Goldreich and Itai~\cite{bgi} varies the transmission probability to match the number of contenders. Their randomised algorithm takes $O(D\log n+\log^2 n)$ rounds with high probability, where $D$ bounds the source eccentricity. Czumaj and Rytter~\cite{cr} achieve $O(D\log(1+n/D)+\log^2 n)$ with high probability for directed networks with given eccentricity. The two terms reflect distinct obstacles. Kushilevitz and Mansour~\cite{km} give an $\Omega(D\log(n/D))$ expected-time lower bound for unknown networks of diameter $D$. Alon et al.~\cite{alon} construct radius-two networks on which every broadcast schedule takes $\Omega(\log^2 n)$ rounds even with known topology. With collision detection on undirected networks, Ghaffari, Haeupler and Khabbazian~\cite{ghk} obtain $O(D+\log^6 n)$ rounds with high probability.

\stage{Wake-up and election}
Selective families isolate senders among unknown contenders~\cite{cms}. In wake-up, stations may start at different times. Czumaj and Davies~\cite{cd} use universal synchronisers for wake-up and block synchronisers for broadcast. Their deterministic broadcast algorithm takes $O(n\log n\log\log n)$ rounds in the worst case given the size, distance and maximum in-degree parameters. For leader election, their randomised framework~\cite{election} gives expected time of the order of the broadcast bound or a fixed budget larger by a factor $O(\sqrt{\log n})$, both with high probability of correct election. In a directed network a leader provides a common destination, but a broadcast by the leader supplies no reverse paths.

\stage{Gathering and packet size}
On an unknown tree directed towards its root with small labels, Chrobak et al.~\cite{ccgk} gather deterministically in $O(n)$ rounds with unrestricted packets and $O(n\log n)$ with one rumour per packet. On general directed networks Chrobak, Costello and G\k{a}sieniec~\cite{ccg} obtain $\widetilde O(n^{3/2})$ deterministic rounds. They obtain $\widetilde O(n)$ on acyclic networks with acknowledgements of reception by at least one neighbour. Our acyclic delivery procedure uses no feedback. In undirected networks with bounded packets, the collision-free layerings of Ghaffari and Haeupler~\cite{gh} support gathering and coded multi-message broadcast, giving $O(n\log n)$ randomised gossiping with high probability.

\stage{Topology and direction}
With known undirected topology, schedules can exploit both the diameter and maximum degree $\Delta$~\cite{cmx}. Xin, Manne and Yao~\cite{xmy} give the bound $O(D+\Delta\log n/\log\Delta)$ for $\Delta\ge2$. Even with unknown topology, bidirectional links allow a depth-first traversal. If the labels are exactly $[n]$, one pass gives everyone its neighbours. Station 1 can then start a single token carrying the visited set and the messages. Each tree edge is traversed in both directions, and a second traversal distributes the result in $O(n)$ rounds altogether. For polynomially bounded labels and known $n$, Vaya~\cite{vaya} obtains $O(n\log^2 n\log\log n)$ deterministic rounds using leader election. Neither traversal argument is available on a one-way arc.

\stage{Directed radio gossiping}
Chrobak, G\k{a}sieniec and Rytter~\cite{cgr,randcgr} studied the gap between broadcast and gossiping. With unrestricted packets they obtain $O(n\log^4 n)$ randomised gossiping with high probability. Czumaj and Rytter~\cite[Theorem~6]{cr} give a Las Vegas algorithm completing gossiping within $O(n\log^2 n)$ rounds with probability at least $1-1/n$. For deterministic gossiping an oblivious schedule can require $\Omega(nD)$ rounds~\cite{gl}. In our algorithm the deadline is public, while earlier receptions determine the senders.

The label range matters even when it changes the length of each label by only a constant factor~\cite{gppr}. Table~\ref{tab:bounds} compares deterministic upper bounds. Permutation selectors~\cite{ksyc} guarantee isolations in prescribed orders. Wu and Chrobak~\cite{wc} exploit sparsity, and Xin develops path selectors~\cite{xp}, reporting by one witness per key~\cite{xs} and bounds depending on the number of arcs~\cite{xa}. In particular $\widetilde O(n+(n(m-n))^{3/5})$ rounds suffice~\cite{xa}, already nearly linear when $m-n=O(n^{2/3})$.

Xin's general protocol~\cite{xn} lets each receiver exclude schedules using its partial knowledge of the graph. The stations then agree on an index outside their private exclusion lists. Our protocol uses the linear range to assign exclusive slots and transfer them between stations. Reusing a successful schedule has precedents in radio gossiping~\cite{grx,ksyc,xs}. Here replay reveals the outgoing arcs of overlapping walks, after which we can merge their vertices in a single forest.

\section{Reduction to three tasks}\label{sec:reduction}
It suffices to find two spanning trees. We show how to do so using three procedures. The first delivers records through an acyclic part of the network. The second finds closed walks meeting every cycle. The third joins the stations on these walks. We state exactly what each procedure must achieve before proving the reduction.

\subsection{What a group can do}\label{sec:groups}
A group $C$ is represented by its set of station labels, called its \emph{roster}, a root and two directed spanning trees on $C$, one towards the root and one away. All members know this description. The name of a group is $\min C$. Groups partition $V$. Their \emph{quotient} has an arc $C\to C'$ between distinct groups if some physical arc has its tail in $C$ and head in $C'$. We suppress loops and parallel arcs. Internal tree paths lift quotient walks to physical walks. A station need not know the quotient or even which groups it can reach. We write $\reach$ for reachability, allowing paths of length zero.

\stage{Sweeps and exchanges}
A \emph{sweep} gives labels $1,\ldots,N$ one slot each in that order. Every participating sender transmits its packet, frozen at the start of the sweep, in its own slot. All other stations listen. Each transmission reaches all outgoing neighbours. A first sweep with all stations participating therefore reveals all incoming lists.

To \emph{exchange} data in a group of size $a$, take the inward tree in postorder, sending once along each arc the union collected so far. On the outward tree send the complete union once per arc, parents before children. Pad each order to $a$ slots. The resulting $2a$ slots are the \emph{tree order}. Choose ties by label throughout. On each tree arc the packet names its intended recipient, and other receivers disregard it. Induction up the inward tree and down the outward tree proves delivery.

All groups execute an exchange together in $2N$ rounds. In each of two passes through $[N]$ a group uses the positions of its sorted roster for the corresponding half of its tree order. For instance, on the inward path $6\to3\to1$ with roster $\{1,3,6\}$, the first two positions $1,3$ are used by $6,3$, respectively. Since rosters are disjoint, at most one station transmits in a slot. The sender can rely on the indicated tree arc without requiring feedback.

\stage{Replay}
A \emph{chronological walk} is a physical walk whose successive arcs carried successful transmissions in strictly increasing rounds. A record may wait at a station. A log consists of one bit per station per round, stored locally, indicating whether that station transmitted. The following observation explains why a log has value even after the original packets have been discarded.

\begin{lemma}[Replay]\label{lem:replay}
A log of length $t$ can deliver fresh records in $t$ rounds along every chronological walk of the logged execution simultaneously.
\end{lemma}
\begin{proof}
Repeat every send or listen decision. Send the union of the fresh records currently held, transmitting even when it is empty. Accept every successful receipt and keep the union. The transmitter set in each round is unchanged, so the fixed network gives the same successful sender--receiver pairs. Induction on the successive transmissions of a walk proves the assertion. Unrestricted packets permit all the inductions to hold at once.
\end{proof}

\begin{figure*}[!t]
\centering
\begin{tikzpicture}[font=\small,bi/.style={semithick,{Stealth[length=1.7mm]}-{Stealth[length=1.7mm]}}]
\node[panel] at (1.96,1.86) {Overlapping regions};
\node[panel] at (9.51,1.86) {A return through two isolated regions};
\draw[dashed,rounded corners=4pt] (-.59,-1.46) rectangle (4.53,1.46);
\foreach \i/\xx in {A/0,B/3.95,C/7.53,E/11.48}{\node[marked] (\i) at (\xx,0) {$\i$};}
\node[v] (x) at (1.975,0) {$x$};
\node[v] (u) at (6.08,0) {$u$};\node[v] (v) at (12.93,0) {$v$};
\node[v] (p) at (9.505,1.04) {$p$};\node[v] (q) at (9.505,-1.04) {$q$};
\draw[bi] (A)--(x);\draw[bi] (x)--(B);
\draw[bi] (B) to[out=50,in=130,looseness=1] (C);
\draw[bi] (C)--(u);\draw[bi] (E)--(v);
\foreach \i/\j in {C/p,p/E,E/q,q/C}{\draw[arr] (\i)--(\j);}
\node[box,minimum width=4.98cm,fill=black!6] (m) at (1.975,-2.58) {$\{A,x,B\}$ \quad $5\ge 2s$};
\node[box,minimum width=7.82cm,fill=black!6] (r) at (9.505,-2.58) {$\{C,u,p,E,v,q\}$ \quad $8\ge 2s$};
\draw[arr] (1.975,-1.52)--(m);\draw[arr] (9.505,-1.52)--(r);\draw[bi] (m)--(r);
\end{tikzpicture}
\caption{Two ways to double the threshold at $s=2$. Shaded groups have size two and white groups size one. On the left the regions of $A$ and $B$ share $x$. On the right the detector finds a return through the contractions of $\{C,u\}$ and $\{E,v\}$. The merger therefore forms groups of sizes five and eight. Both exceed the new threshold four.}\label{fig:scale}
\end{figure*}
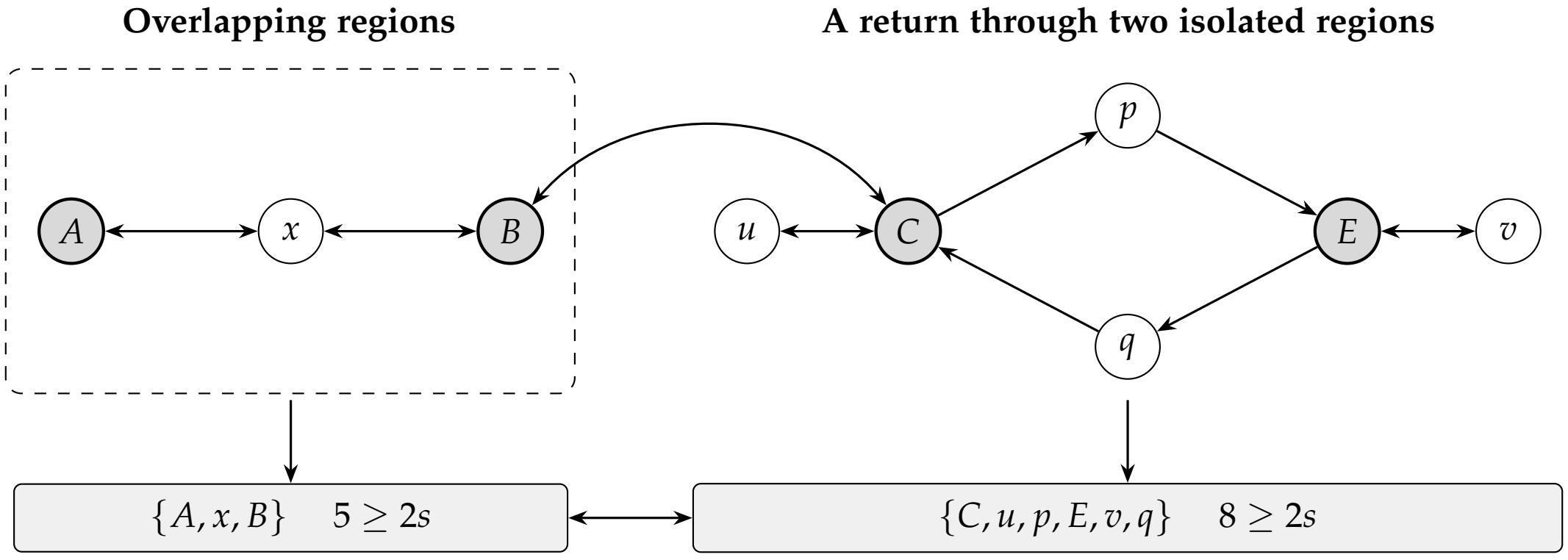
\stage{The three tasks}
The first two tasks use any collection of whole groups. Stations outside it stay silent. The third uses all stations. All procedures have public durations, using silent padding if needed. Calls start with fresh temporary state. The network itself never changes, so even an arc ignored by a procedure can cause interference.
\begin{enumerate}[label=(\roman*),leftmargin=2.1em]
\item \emph{Acyclic delivery} (Proposition~\ref{prop:dag}). If the participating quotient is acyclic, each station receives the records of all stations that can reach it in the participating graph, in $O(NL^3)$ rounds.
\item \emph{Returns} (Proposition~\ref{prop:detect}). A return is a chronological walk leaving a group and ending in that group, possibly at a different member. In $O(nL^3)$ rounds every cycle of the participating quotient contains a group in which a station records a return. The recording station knows its route. A return need not follow the cycle it meets.
\item \emph{Merger} (Proposition~\ref{prop:merge}). Let $H$ be a spanning subgraph of the physical graph in which each weak component is strongly connected. Given only their own outgoing lists in $H$, the stations form one group per component, with its full description, in $O(NL^2)$ rounds.
\end{enumerate}

\subsection{The threshold invariant}\label{sec:threshold}
We double a lower bound on the smallest, over all quotient cycles, of the largest group size on that cycle. Individual groups may stay small through several iterations. At threshold $s$ a group is \emph{large} if it has at least $s$ stations and \emph{small} otherwise. Our invariant is
\begin{equation}\label{eq:inv}
  \min_{\text{cycle } Z\text{ of }Q}\ \max_{C\in Z}|C|\ \ge s .\tag{$\mathcal I_s$}
\end{equation}
Here $Q$ is the current quotient and the minimum of the empty set is $+\infty$. Equivalently, every directed cycle of $Q$ visits a large group.

The invariant holds for singletons at $s=1$. Fix one iteration. Let $F$ and $D$ be the large and small groups of its initial quotient $Q$. Thus $Q[D]$ is acyclic. For $A\in F$ define its \emph{region}
\[
       R_A=\scc_{Q[D\cup\{A\}]}(A).
\]
This is the strongly connected component of $A$ when all other large groups are removed. We also use $R_A$ for its set of physical stations. It contains exactly one old large group. Throughout this iteration identify $R_A$ by $\min A$. Two different regions can have the same minimum station, but their defining groups are disjoint.

Call a region \emph{isolated} if it meets no other region. Set aside every group belonging to a non-isolated region. Contract each isolated region to one group. The contracted groups and the groups outside all regions form the \emph{working quotient} $Q'$. These operations are local once stations know their memberships and which of their regions intersect others.

\begin{lemma}[Two large groups]\label{lem:two}
Every directed cycle of $Q'$ contains at least two contracted regions, counting a singleton region as contracted.
\end{lemma}
\begin{proof}
A cycle avoiding the regions would be a cycle of $Q[D]$. If it met just $R_A$, it would contain a small group $Y$ outside $R_A$, since quotient loops are suppressed. Within $R_A$ go from $A$ to the tail group of the exit arc. Follow the cycle through $Y$ until it re-enters $R_A$ and return inside $R_A$ to $A$. This walk witnesses $Y\in R_A$, a contradiction.
\end{proof}

\noindent\textbf{Progress in one iteration.} After an iteration at threshold $s$, every surviving quotient cycle contains a group of size at least $2s$. Figure~\ref{fig:scale} shows the two ways to obtain such a group.

\begin{algo}{Gossiping by threshold doubling}\label{alg:gossip}
\item Sweep all labels to learn incoming lists. Start with singleton groups and $s=1$.
\item While $s<n$, perform the following steps.
\begin{enumerate}[label=(\alph*)]
\item Deliver the incoming lists and group descriptions through $Q[D]$. Save the log.
\item Find the regions, set aside intersecting regions and contract isolated ones.
\item Find returns in $Q'$. Save the routes and the log.
\item Certify the arcs of the regions and returns. Merge their union together with the old group trees. Set $s\gets 2s$.
\end{enumerate}
\item Exchange the original messages and incoming lists in the final group. Output the labelled messages and graph, then halt.
\end{algo}

We next implement steps (b) and (d) of Algorithm~\ref{alg:gossip}. All references to old groups use the partition at entry to the iteration. Stations retain these descriptions until the merger.

\subsection{Finding and comparing regions}\label{sec:regions}
The members of $A$ know which arcs enter them. To find their region, they must first learn which stations can reach them through small groups. The incoming lists of these stations then allow a search in the opposite direction by local computation.

\begin{lemma}[Region discovery]\label{lem:regions}
After step (a), each station can learn every region containing it, its two trees and whether it is isolated, using three replays of step (a) and $8N$ additional rounds.
\end{lemma}
\begin{proof}
Sweep the archives obtained at small stations in step (a). Each large group $A$ exchanges the receipts and its own incoming lists. This takes $3N$ rounds. Write $P_A$ for the small groups having a path to $A$ with only small groups before the last vertex. Each small-group record received in $A$ came by such a path. Conversely, the delivery in step (a) carried every record of a group in $P_A$ to the tail of the last arc of such a path. The sweep served that arc. Thus each member of $A$ knows all group descriptions and incoming lists on $P_A\cup\{A\}$.

Discard incoming arcs with unrepresented tails. The remaining lists give the full induced graph. All represented groups can reach $A$, so the groups reachable from $A$ there belong to $R_A$. Conversely, every group on a path inside $R_A$ can return to $A$ and was represented. Local search therefore gives exactly $R_A$ (\fig{region}). All members of $A$ select the same inward and outward trees by deterministic graph search with the same root and label order.

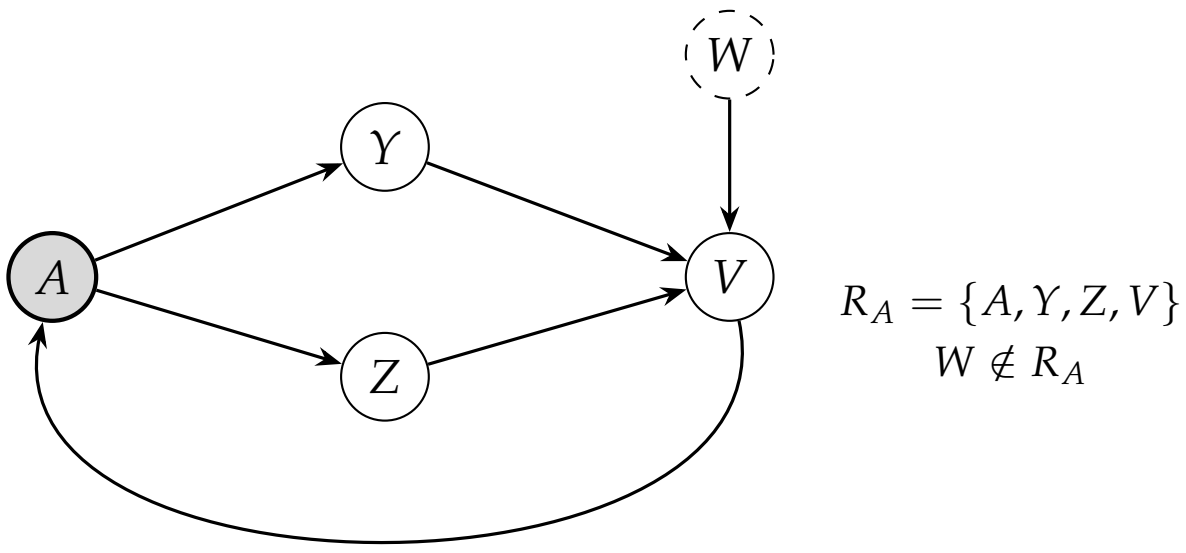
\begin{figure}[!htbp]
\centering
\begin{tikzpicture}[font=\small]
\node[marked] (a) at (0,0) {$A$};\node[v] (b) at (2.2,.86) {$Y$};
\node[v] (c) at (2.2,-.66) {$Z$};\node[v] (d) at (4.48,0) {$V$};
\node[v,dashed] (e) at (4.48,1.47) {$W$};
\draw[arr] (a)--(b);\draw[arr] (a)--(c);\draw[arr] (b)--(d);\draw[arr] (c)--(d);
\draw[arr] (d) to[out=-78,in=-102,looseness=1.1] (a);\draw[arr] (e)--(d);
\node[lab,anchor=west] at (5.08,-.37) {$R_A=\{A,Y,Z,V\}$\\[2pt]$W\notin R_A$};

\end{tikzpicture}
\caption{One return through $V$ could miss a branch. The incoming lists reveal both. All five groups reach $A$, but $A$ cannot reach $W$ in the graph shown.}\label{fig:region}
\end{figure}
We use two operations to communicate between each large group and its region. The small stations replay the same log each time. Relays carry all records, including those for regions to which they do not belong. Filter by region only at the destination.
\begin{itemize}
\item \emph{Out.} Sweep the common packets of all large groups into the small groups. Replay from the small stations with their receipts. The packet of $A$ reaches every member of $R_A$, since a path from $A$ to a small group in $R_A$ can be chosen with only small groups after its first vertex. The initial sweep serves the first arc and the replay serves the rest.
\item \emph{In.} Replay with the contributions of small stations. Sweep the accumulated records into large groups, then exchange there, including the large stations' own contributions. A path back to $A$ has a last arc into $A$. The replay serves the prefix, the sweep serves this last arc and the exchange reaches every member of $A$.
\end{itemize}
Both arguments include the case of a single boundary arc, since delivery also serves the station's own group. Large groups keep their own packets. Use \emph{Out} to distribute the region descriptions. A station retains exactly the lists containing it. If it occurs in two or more, it sends a flag for each, keyed by defining group and source. Use \emph{In} to collect the flags. A region receives a flag exactly when it intersects another. A second \emph{Out} distributes this decision. These three operations add three replays and $(1+3+1)N$ rounds to the initial $3N$.
\end{proof}

Each isolated region can now adopt its description and take its ordinary group name. Every member of an intersecting region sits out the detector and its replay. Those stations participate again in the merger.

\subsection{Certification and progress}\label{sec:certify}
The detector supplies returns to their endpoints. The merger needs arcs at their tails. A replay changes who knows the route without ever sending a packet backwards.

\begin{lemma}[Certification]\label{lem:cert}
Let $H$ be the union of both trees of every old group, both trees of every region and the physical arcs crossing between working groups on recorded returns. Every weak component of $H$ is strongly connected. Each station learns its outgoing arcs in $H$ in one exchange and one replay of step (c).
\end{lemma}
\begin{proof}
A group or region is strongly connected on its two trees. The working groups visited by one return, with its crossing arcs, are strongly connected since its endpoints belong to the same group. Intersecting strongly connected subgraphs have strongly connected union. Every weak component is such a union, including a single old group if untouched.

Each station already knows the old group and region trees containing it. Exchange the complete return descriptions in the disjoint working groups. Every return is now known at its starting station. Replay the detector with these descriptions, forwarding unions throughout. By Lemma~\ref{lem:replay}, every sender on a return has the complete description by the time it needs to forward it. Inspect every description held initially or received during replay and retain the crossing arcs with one's own label as tail. These and the known tree arcs give exactly the required outgoing lists.
\end{proof}

\begin{lemma}[Progress]\label{lem:double}
Given the three procedures, one iteration of Algorithm~\ref{alg:gossip} transforms a partition satisfying $\mathcal I_s$ into a partition satisfying $\mathcal I_{2s}$.
\end{lemma}
\begin{proof}
A component containing intersecting regions contains their two distinct large groups. Each recorded return projects to a nontrivial closed walk in $Q'$ and thus contains a directed cycle. By Lemma~\ref{lem:two} the component of that return also contains at least two old large groups. All these components have at least $2s$ stations.

Every other output is an unchanged vertex of $Q'$, possibly an isolated region. A cycle made entirely of such outputs was already a cycle of $Q'$ and meets no recorded return. This contradicts the detector guarantee. The merger supplies the descriptions of the new groups.
\end{proof}

It remains to prove the three specifications. Their proofs use only the physical reception rule and the group descriptions available at the start of each call.

\section{Delivery on an acyclic quotient}\label{sec:dag}
In topological order we could process each group after all its predecessors. The stations do not have this order. Instead, each station uses records that have already arrived to decide when to compete for the channel. A missing record would then identify a single sequence of unsuccessful tests. We bound the number of possible sequences and choose a table that excludes all of them.

\begin{proposition}[Acyclic delivery]\label{prop:dag}
Suppose the participating groups induce an acyclic quotient and all other stations are silent. In $O(NL^3)$ rounds each participating station can obtain exactly the inputs of the stations from which it is reachable in the participating graph. Each such transfer has a chronological walk in the log.
\end{proposition}

\subsection{The schedule}\label{sec:schedule}
A tag is a station label. A station starts with its own input tagged by its label, even for an empty input. The archive it keeps is the union of the tagged inputs it has received and its own. A \emph{checkpoint} sweeps all frozen archives and then exchanges the updated archives within groups. This costs $3N$ rounds. Any input at a tail at entry to a checkpoint reaches every member of each group into which the tail has an arc.

For participating groups $x\reach v$ let
\[
 \begin{aligned}
 I(x,v)&=\{u:x\reach u\reach v\},\\
 p_x(v)&=\sum_{u\in I(x,v)\setminus\{x,v\}} |u|.
 \end{aligned}
\]
Thus $p_x(v)$ counts the physical stations strictly between the endpoints on the union of all quotient paths. We extend the delivery guarantee from pairs with $p_x(v)\le r$ to pairs with $p_x(v)\le R=\floor{5r/4}$. Only $r,R$ are used in the schedule. Throughout this section $K=2^{13}$.

\begin{algo}{Acyclic delivery}\label{alg:deliver}
\item Exchange archives inside each group. Perform nine checkpoints and put $r=8$.
\item While $r<n$, execute one extension as follows.
\begin{enumerate}[label=(\alph*)]
\item Freeze each group's common tag set. Sweep group names and frozen sets. Exchange the receipts within each group, keeping the receiving head and sending tail of each arc.
\item Reset the internal counters and restart the public table. Execute $2L$ blocks, each consisting of one checkpoint and $KL$ scans of $[N]$.
\item Exchange the current archives within groups. Set $r\gets\floor{5r/4}$.
\end{enumerate}
\item Return the archives. Retain the local send and listen decisions for replay.
\end{algo}

\stage{A scan}
Visit tags $1,\ldots,N$ in order, using a two-round \emph{tick} per tag. At tag $i$ enable precisely the groups whose frozen set contains $i$. Both slots of a tick use the archive held at its start. All unscheduled stations listen. Add all successful receipts to the archive at the end of the tick. Frozen tag sets and lists from step (a) remain separate and unchanged.
\begin{enumerate}
\item \emph{External slot.} Use the next table row, a pair $(M,J)$ of subsets of $[N]$. A station in an enabled group sends if its own label belongs to $M$ and its group name belongs to $J$. Advance the table even if no one sends.
\item \emph{Internal slot.} In each enabled group $C$, let $X$ consist of the stations in $C$ with an incoming arc from another enabled group. If $X$ is empty, listen. Otherwise take the next slot of the $2|C|$ tree order, using a separate cyclic counter for each nonempty $X$. Advance the counter even at a padding slot. Only the counter for the current $X$ advances.
\end{enumerate}
The arc lists from step (a) give all members of $C$ the same $X$ independently of the masks. Its counter begins at the first tree slot and persists across other tags and checkpoints. The table has $2KL^2N$ rows, one per tick. Section~\ref{sec:table} constructs it from $n,N$ alone.

\begin{figure}[!htbp]
\centering
\begin{tikzpicture}[x=.70cm,y=.96cm,font=\small]
\foreach \name/\xx in {w/0,b/2.7}{\node[marked] (\name) at (\xx,0) {$\name$};}
\foreach \name/\xx in {r/5.4,c/8.1,v/10.8}{\node[v] (\name) at (\xx,0) {$\name$};}
\draw[arr,dashed] (w)--node[below=1pt,lab] {may fail} (b);
\draw[arr,dashed] (1.6,1.16)--node[above left=-1pt,lab] {external} (b);
\draw[strong] (b)--node[below,lab] {$t_1$} (r);
\draw[strong] (r)--node[below,lab] {$t_2$} (c);
\draw[strong] (c)--node[below,lab] {$t_3$} (v);
\draw[decorate,decoration={brace,amplitude=4pt}] (3.12,.58)--(11.12,.58) node[midway,above=5pt,lab] {protected suffix, $t_1<t_2<t_3$};
\node[lab] at (0,-.8) {$w\in X$};\node[lab] at (2.7,-.8) {$b\in X$};\node[lab] at (5.4,-.8) {root};
\end{tikzpicture}
\caption{The tree walk passes through the root $r$. The last vertex in $X$ is $b$. Even if the transmission from $w$ to $b$ fails, the record already held by $b$ reaches $v$ in the same period.}\label{fig:suffix}
\end{figure}
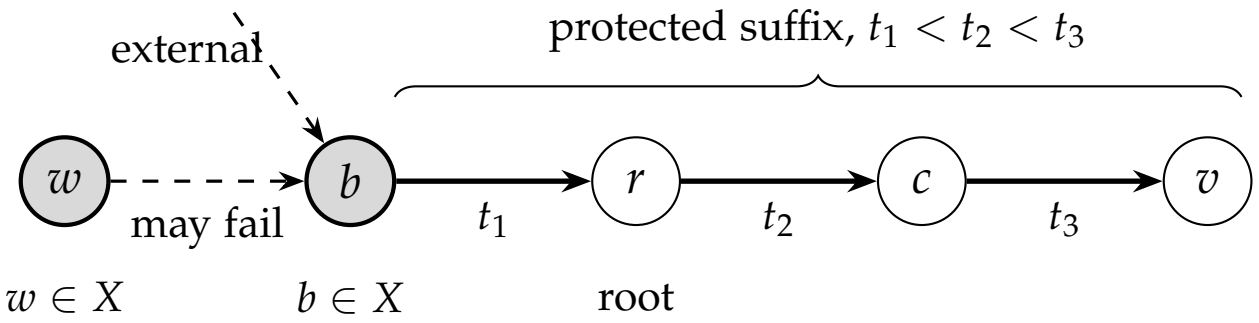

\stage{Why the counter is indexed by $X$}
Possible external interference in an internal slot is confined to heads in $X$. We need successful transmissions only after the last such head on a tree walk (\fig{suffix}).

\begin{lemma}[Protected suffix]\label{lem:suffix}
Let $X$ be a nonempty subset of a group $C$. In a full tree order, suppose that all designated senders transmit, with no other internal senders and no external interference at heads outside $X$. Each member of $C$ is then reachable in this order by a chronological walk from some member of $X$.
\end{lemma}
\begin{proof}
Take the walk from any member of $X$ to the root and then to the desired member. All its tree slots are strictly increasing. Start at its last vertex in $X$. Every remaining reception is protected. For a destination in $X$ the empty suffix suffices.
\end{proof}
Any interval with $4|C|$ enabled occurrences of the same nonempty $X$ contains a complete aligned tree order for that counter. Indeed, include any intervening advances of this same counter to get consecutive steps. Two periods' worth of steps contain a full period starting at slot one. Each successive hop is in a later tick. By Lemma~\ref{lem:suffix}, if all heads in $X$ held a record at the start of the interval, every member holds it at the end.

\subsection{Tags shared by the next relays}\label{sec:common}
Assume that for all pairs with $p_x(v)\le r$, every input of $x$ has reached every member of $v$ before the extension. Initially this holds because eight interior stations permit at most nine arcs on a quotient path. The initial exchange and nine checkpoints suffice.

Fix $x\reach v$ with $r<p_x(v)\le R$. For $a\in I(x,v)$ define
\[
        H(a)=\{z\in I(x,a):p_x(z)>r\},\qquad h(a)=|H(a)|.
\]
The \emph{rank} $h(a)$ counts groups to which the induction hypothesis need not apply. These sets are nested along paths, as are the strict interiors measured from $x$. Thus $h(a)=0$ exactly when $p_x(a)\le r$. For any fixed reference $a$, we want many tags common to the groups whose rank exceeds half of $h(a)$. These tags must also silence every competitor unreachable from $x$.

\begin{lemma}[Common tags]\label{lem:common}
There is a set $W$ of $r$ interior tags such that for every $a\in I(x,v)$ with $h(a)>0$ there is a subset $T_a\subseteq W$ of size $m=\floor{r/2}$ satisfying both conditions.
\begin{enumerate}
\item If $x\reach U\reach a$ and $h(U)>h(a)/2$, the frozen set of $U$ contains $T_a$.
\item Every group whose frozen set meets $T_a$ is reachable from $x$.
\end{enumerate}
\end{lemma}
\begin{proof}
Order the interior stations by a topological order of their groups, breaking ties by label. Take the last $r$ tags for $W$. For each of their origin groups $u$ we have $p_u(v)\le r$, since every station contributing to $p_u(v)$ occurs later.

For each $z\in H(a)$, count the tags of $W$ strictly between $x$ and $z$. There are more than $3r/4$, since $p_x(z)>r$ and we discarded at most $R-r\le r/4$ stations. If $b$ tags occur in a strict majority of these sets, their average size is at most $b+(r-b)/2$. Thus $b>r/2$. Select any $m$ of these majority tags.

For a group $U$ as in the statement, $H(U)$ contains a strict majority of $H(a)$. For each selected tag there is therefore some $z\in H(U)$ having it in its interior. The origin $u$ of that tag reaches $U$ and $p_u(U)\le p_u(v)\le r$. The induction hypothesis puts it in the frozen set of $U$. Finally $x$ reaches every origin in $W$ and every copy travelled on real arcs.
\end{proof}
\begin{figure*}[!t]
\centering
\begin{tikzpicture}[font=\small]
\node[panel] at (4.2,2.35) {Groups and their ranks};
\node[v] (x) at (0,0) {$x$};
\node[box,inner sep=3pt] (u) at (1.45,0) {$U$\\[-1pt]\footnotesize $|U|{=}28$};
\foreach \id/\xx/\yy in {1/3/0,2/4.5/1.02,3/4.5/-1.02,4/6/0}{\node[v] (z\id) at (\xx,\yy) {$z_{\id}$};}
\node[marked] (v) at (7.44,0) {$v$};\node[v] (y) at (8.84,0) {$y$};
\foreach \a/\b in {x/u,u/z1,z1/z2,z1/z3,z2/z4,z3/z4,z4/v,y/v}{\draw[arr] (\a)--(\b);}
\foreach \xx/\yy/\hh in {0/-.77/0,1.45/-.77/0,3/-.77/1,4.5/1.73/2,4.5/-1.73/2,6/-.77/4,7.44/-.77/5}{\node[lab] at (\xx,\yy) {$h{=}\hh$};}
\node[lab] at (8.84,-.77) {outside};
\node[lab] at (1.15,1.39) {$r=27,\ R=33$};
\draw[black!50] (9.59,-1.52)--(9.59,2.01);
\begin{scope}[shift={(11.27,1.08)}]
\node[panel] at (1.18,1.27) {Interior tags from $W$};
\fill[black!12] (-.73,.28) rectangle (1.38,-2.52);
\foreach \yy in {.28,-.28,-.84,-1.4,-1.96,-2.52}{\draw[black!40] (-.73,\yy)--(3.33,\yy);}
\foreach \xx in {-.73,.73,1.38,2.03,2.68,3.33}{\draw[black!40] (\xx,.28)--(\xx,-2.52);}
\node[lab] at (0,.66) {$U$ ($23$)};
\foreach \i in {1,2,3,4}{\node[lab] at ({.405+.65*\i},.66) {$z_\i$};\node[lab] at (-1.16,{.56-.56*\i}) {$z_\i$};}
\node[lab] at (-1.16,-2.24) {$v$};
\foreach \j in {0,1,2,3,4}{\fill (0,{-.56*\j}) circle (2pt);}
\foreach \i/\j in {1/1,1/2,1/3,1/4,2/3,2/4,3/3,3/4,4/4}{\fill ({.405+.65*\i},{-.56*\j}) circle (2pt);}
\node[lab,anchor=east] at (-.76,-2.91) {Rows};
\foreach \xval/\tot in {0/5,1.055/4,1.705/2,2.355/2,3.005/1}
  \node[lab] at (\xval,-2.91) {\ifnum\tot>2\bfseries\fi\tot};
\end{scope}
\end{tikzpicture}
\caption{Choosing $T_v$ and testing the rank. Only $U$ has more than one station. Keeping the last 27 of the 32 interior tags drops five from $U$. A dot means that the tag lies strictly between $x$ and the row group. The 23 retained tags from $U$ occur in all five rows, so one column represents them all. The tag of $z_1$ appears in four rows. The shaded columns therefore give exactly the tags present in a strict majority of rows. Choose any $\floor{27/2}=13$ of these $23+1$ tags for $T_v$. Each enables $z_4$ and $v$ while silencing $y$, which $x$ cannot reach. Tracing backwards from $v$, we keep $v$ as reference at $z_4$ since $4>5/2$. Both predecessors of $z_4$ have rank $2\le5/2$, forcing a change of reference.}\label{fig:chain}
\end{figure*}
The same $W$ works for the entire pair $x,v$. Thus $r$ bits per block specify the subset used in that block.

\stage{Reading Figure~\ref{fig:chain}}
$p_x(v)$ counts stations and $h(v)$ counts groups. Both branches contribute to $p_x(v)=28+4=32$. Exactly five groups, $z_1,\ldots,z_4,v$, have more than 27 stations in their strict interiors. Hence $h(v)=5$. The example illustrates the test even though the initial checkpoints already ensure delivery.

\subsection{Tracing one missing record}\label{sec:chain}
Suppose an input of $x$ is missing at $v$ after the closing exchange. It was then missing at every member of $v$ just before that exchange. We trace one absence backwards. The trace is an argument about a completed execution. Stations never compute it.

Fix a topological order and, for each reference group $a$ of positive rank, one choice of $T_a$ from Lemma~\ref{lem:common}. Call a row \emph{chosen} if its tag belongs to the current $T_a$. For the trace a row denotes its whole tick, including both slots. We inspect the rows from last to first, consuming each at most once.

\stage{State at a decision}
At the start of a move we have a station in group $C$ missing the input just after the last unread row. The reference $a$ satisfies
\[
              x\reach C\reach a,\qquad h(C)>h(a)/2>0.
\]
Initially $C=a=v$. A head in $C$ is \emph{exposed} if it has an external predecessor reachable from $x$. At least one such head exists since $C\ne x$.

\stage{Crossing a checkpoint}
The current block is always the block of the last unread row. Whenever we consume its first row, we cross the opening checkpoint \emph{before} making another decision. A record missing just after a checkpoint was also missing just before it, since archives only grow. An unfinished search continues in the preceding block with its reference, count and candidates unchanged. This convention applies also when the first row has just completed a search.

\stage{Move 1. Change the reference}
If some exposed head has a reachable external predecessor $u$ in a group $U$ with $h(U)\le h(a)/2$, discard the unread prefix of the current block. This can be the whole block. The input was missing at our station immediately after the opening checkpoint. Had $u$ held it at checkpoint entry, the sweep and exchange would have delivered it to every member of $C$. Thus $u$ lacked it at entry. Cross that checkpoint and start a new move at $u$ with $C=a=U$. Rank zero contradicts the induction hypothesis. Otherwise the new rank is at most half the old one.

\stage{Move 2. Keep the reference}
In the remaining case, at every tag in $T_a$, Lemma~\ref{lem:common} enables $C$ and precisely the reachable groups among its external predecessors. Thus $X$ is the same nonempty set of exposed heads on all chosen rows. Conduct the following two searches in order.
\begin{enumerate}
\item \emph{Find a missing exposed head.} In the initial group $v$ every member lacks the input, so choose any exposed head without reading a row. In each later group read backwards until $4|C|$ chosen rows have been consumed. If all exposed heads had held the input at the earlier boundary, Lemma~\ref{lem:suffix} and the counter for $X$ would have delivered it to our missing station. Choose an exposed head that lacked it at that boundary.
\item \emph{Find a missing predecessor.} Let $S$ be the $d$ external predecessors of this head reachable from $x$. Prefer the first $\ceil{d/2}$ in topological order of their groups, breaking ties by label. Write $g(u)$ for the group name of $u$. Starting with the next unread row, read backwards until a chosen row satisfies
\[
 M\cap S=\{u\},\quad g(u)\in J,\quad \min C\notin J       \tag{1}\label{eq:mask}
\]
for a preferred $u$. The mask $M$ isolates $u$ among $S$, and $J$ enables its group. The tag disables every external predecessor outside $S$. Thus $u$ was the unique transmitting in-neighbour, and the head was listening because its group was excluded by $J$. Since the head lacked the input at tick end, $u$ lacked it at tick entry. Consume this row and start the next move at $u$ in its group, keeping $a$.
\end{enumerate}

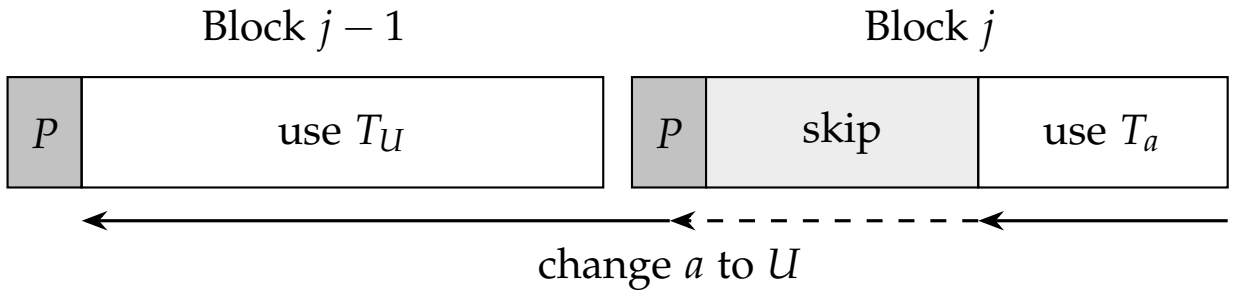
\begin{figure}[!htb]
\centering
\begin{tikzpicture}[font=\footnotesize,x=1cm,y=1cm]
  \node at (1.96,1.04) {Block $j-1$};
  \node at (6.10,1.04) {Block $j$};
  \foreach \x in {0,4.13}{
    \draw[fill=black!24] (\x,0) rectangle ++(.49,.73);
    \node at (\x+.245,.36) {$P$};
  }
  \draw (.49,0) rectangle (3.94,.73);
  \draw[fill=black!7] (4.62,0) rectangle (6.42,.73);
  \draw (6.42,0) rectangle (8.07,.73);
  \node at (2.215,.36) {use $T_U$};
  \node at (5.52,.36) {skip};
  \node at (7.24,.36) {use $T_a$};
  \draw[arr] (8.07,-.22)--(6.42,-.22);
  \draw[arr,dashed] (6.42,-.22)--(4.38,-.22);
  \draw[arr] (4.38,-.22)--(.49,-.22);
  \node[below] at (4.38,-.27) {change $a$ to $U$};
\end{tikzpicture}
\caption{Read from right to left. A change of reference skips the unread prefix of block $j$ and crosses its opening checkpoint $P$. No row of block $j$ uses $T_U$.}\label{fig:blocks}
\end{figure}

\stage{One subset per block}
Only the start of a new move permits a reference change. Neither search can change it. Move~1 skips the entire unread prefix, so the new subset is first used in a strictly earlier block (\fig{blocks}). In particular a success on the first row of a block cannot cause that block to be read again. Every inspected row of a block therefore uses the same $T_a$.

Every completed move goes strictly earlier in topological order and preserves the rank inequality, unless it gives the rank-zero contradiction. If no rows remain, stop the trace. If either search reaches the start of the extension unfinished, charge all its inspected rows to that search. Its chosen rows still count. These conventions partition the rows into discarded prefixes, internal searches and external searches.

\begin{lemma}[Cost of the trace]\label{lem:chain}
The trace discards at most $L$ block prefixes and spends at most $4R$ chosen rows looking for exposed heads. The external searches satisfy $\sum d\le 2R$, including a possible final unfinished search.
\end{lemma}
\begin{proof}
The initial rank is at most $n$. After $L$ changes the rank would be at most $n/2^L<1$. After the initial group, the current groups are distinct and strictly interior. Their total size is at most $R$, which gives the internal bound.

Every external candidate is strictly interior. A predecessor in $x$ would trigger a reference change. Charge a successful search to the candidates in the selected group or later in the order. There are at least $d/2$ such stations by preference. Every subsequent candidate is strictly earlier than the selected group. Thus all charges are disjoint. A final unfinished external search can charge its entire set, also disjoint from the earlier charges. At most $R$ physical stations can be charged.
\end{proof}

\subsection{One table for all executions}\label{sec:table}
The trace depends on the schedule. We avoid conditioning a row on what the trace reveals about it. We describe all possible failed searches first and require one deterministic table to rule out every description.

Define the dyadic scales $\mathcal D=\{2^i:0\le i\le\ceil{\log n}\}$. Number the $2KL^2N$ rows chronologically, ignoring checkpoints. For $8\le r<n$, a description specifies $W$ of size $r$ and one subset of size $m=\floor{r/2}$ per block. These subsets specify the chosen rows. It also lists disjoint nonempty intervals of row indices. Each interval has a candidate set $S\subseteq[N]$ of size $1\le d\le n$, the candidates' group names, a receiving group name different from every sending group name, and at least $d/2$ preferred candidates. Require $\sum d\le2R$. A row succeeds for its interval if it satisfies~\eqref{eq:mask} for a preferred candidate.

\begin{lemma}[A universal table]\label{lem:table}
There is one table of mask pairs for $n,N$ such that for every $r$ and every description above, if the intervals contain at least $KrL^2/4$ chosen rows in total, some chosen row succeeds for its interval.
\end{lemma}
\begin{proof}
Choose rows independently. For each row choose $D$ uniformly from $\mathcal D$. Include labels in $M$ independently with probability $1/(2D)$ and group names in $J$ independently with probability $1/2$, independently of $M$.

For a fixed interval, the scale with $d\le D<2d$ has probability at least $1/L$. At this scale, the probability that a specified candidate alone is chosen from $S$ is at least $(1-(d-1)/(2D))/(2D)\ge1/(4D)$. The two group conditions cost a factor four. Isolation events for distinct candidates are disjoint. Hence a row succeeds with probability at least $(1/L)(d/2)/(16D)\ge1/(64L)$. For any fixed description with the requisite number of chosen rows the chance of no success is at most
\[
                 \exp(-KrL/256)=\exp(-32rL).
\]

For fixed $r$, the sorted list $W$ needs $rL$ bits and the block subsets need $2rL$ bits as indicator vectors. An extension requires $n\ge9$, so $L\ge5$. A row index starting at zero fits in $5L$ bits since $2KL^2N\le 2^{L+13}L^2\le 2^{5L}$. For each candidate store its two interval endpoints, label, group name, receiving group name, preference bit and a padding bit. This takes at most $13L+2\le14L$ bits. Identical endpoints recover the same interval. Pad to $3r$ entries, since $2R<3r$. The number of descriptions is at most $2^{45rL}$. As $2^{45}e^{-32}<1/2$, the failure probability summed over all $r$ is at most $\sum_{r\ge8}2^{-rL}<1$.
\end{proof}

Every station takes the first passing table in lexicographic order by testing the finite descriptions. Restarting the same table is valid even after an adaptive execution, because the property holds simultaneously for all descriptions.

\begin{proof}[Proof of Proposition~\ref{prop:dag}]
By the boundary rule in Section~\ref{sec:chain}, one subset describes every inspected row of a block. Use it for the whole block. For an uninspected block take any $m$ elements of $W$. Each block has $KLm$ chosen rows. Even after discarding $L$ prefixes at least $KL^2m$ remain. At most $4R$ are used internally, and at most $R$ end successful external searches, since each moves to a distinct interior group.

For each external search take its interval of scanned rows, omitting its successful row if present. Omit empty intervals. They are disjoint, and Lemma~\ref{lem:chain} bounds the total number of candidates. Since $m\ge3r/8$ and $R\le5r/4$, the intervals contain at least $KL^2m-5R\ge KrL^2/4$ chosen rows. All failed, contradicting Lemma~\ref{lem:table}. This proves the induction step. Records travel only on real arcs, giving the claimed chronological walks and excluding unreachable inputs.

The initial operations take $29N$ rounds and suffice for $n\le8$. Each extension costs $3N+2L(3N+2NKL)+2N=N(5+6L+4KL^2)$ rounds. Since $\floor{5r/4}\ge9r/8$ for $r\ge8$, there are $O(L)$ extensions.
\end{proof}

\section{Finding returns on cycles}\label{sec:detect}
A station stops transmitting when a record comes back to its group. Stations with no prospect of a return must also be allowed to stop. We use marks to keep every station on a missed cycle active. We then prove that all activity ends by a common deadline.

\begin{proposition}[Returns]\label{prop:detect}
On any induced subgraph of whole groups, a deterministic procedure of $O(nL^3)$ rounds records at most one return per station. Every cycle of the participating quotient meets a group in which some station records a return, including its physical route and transmission times.
\end{proposition}

\subsection{Testing for active predecessors}
Silence in one slot could mean a collision. We count the distinct external senders a station has heard in a recent interval. When the active set only shrinks, a row that would have isolated a sender among the earlier contenders still works if that sender remains active.

Put $c=512$. For each $D\in\mathcal D$ use a cyclic list of mask pairs $(M,J)$ as in~\eqref{eq:mask}, where $M$ tests station labels and $J$ tests group names. We now need a guarantee for many individual senders at once.

\begin{lemma}[Isolation at one scale]\label{lem:masks}
There is a list of $cDL$ rows such that for every $S\subseteq[N]$ of size at most $D$, assignment $g:S\to[N]$ and receiving group name $b\notin g(S)$, all but at most $\floor{D/8}$ members $u\in S$ have a row with $M\cap S=\{u\}$, $g(u)\in J$ and $b\notin J$.
\end{lemma}
\begin{proof}
Use independent rows with the probabilities of Lemma~\ref{lem:table} at fixed scale $D$. Each candidate succeeds with probability at least $1/(16D)$, with disjoint successes in a row. A specified subset of more than $D/8$ candidates therefore has a success with probability at least $1/128$. Missing it in all rows has probability at most $e^{-4DL}$. The receiving name and a padded list of labels, group names and subset bits give at most $N(1+2N^2)^D\le2^{3DL}$ tests. A union bound proves existence. The stations take the first passing list in lexicographic order.
\end{proof}

\stage{Ticks and marks}
Each tick has one external slot per $D\in\mathcal D$ in increasing order, then one internal slot. The external slots at each scale cycle through that scale's list from its first row. A group of size $a$ cycles through its $2a$-slot tree order in the internal slots. Its periods start at $\tau=1,1+2a,1+4a,\ldots$. These schedules advance according to the clock even when a sender stops.

At a period start $\tau$ an active station sets its mark bit as follows. For $\tau\le2cD_{\max}L$, where $D_{\max}=\max\mathcal D$, set the bit to one. Later, set it to one exactly when at some scale $D$ it heard at least $D/4$ distinct senders outside its group in the $D$-slots of ticks
\[
                        \tau-2cDL,\ldots,\tau-1 .
\]
The mark lasts for this period only. A mark may spread along the internal tree arcs.

\stage{Route records}
Keep one route for each origin group seen across a group boundary. Every packet identifies the sender and group and carries all retained routes. An external packet also starts a fresh route at its sender. A station accepts external packets only from other groups. In an internal slot it accepts only a packet addressed to it on the designated arc of its own tree. It appends the arc, endpoint groups and round to each received route. Thus \emph{every stored route has crossed a group boundary}. Keep the earliest witness for each origin, breaking ties lexicographically. A route with the receiver's own group as origin is a return. There is no need to distinguish it from a locally initiated record, since the latter is never stored at its source.

\begin{algo}{Detecting returns in a group of size $a$}\label{alg:detect}
\item Start active with empty histories and routes. Log each send or listen decision.
\item For $T=256cnL^2$ ticks, execute the following instructions while active.
\begin{enumerate}[label=(\alph*)]
\item At a period boundary reset the mark by the test above. Freeze the current mark and routes for this tick.
\item In each external slot send if both masks select the station and its group. In the internal slot follow the tree order, adding the mark and intended recipient to the packet. Listen in all other slots.
\item At tick end update histories by scale and store the routes. Take the logical OR of the mark with the bit received on the designated tree arc, if any.
\item On a return save its route and stop. Otherwise stop if this is the last tick of a period and the mark is zero.
\end{enumerate}
\item After stopping, log listening in every remaining slot and ignore all receipts. Keep the log and the saved return, if any.
\end{algo}

\subsection{Why a missed cycle stays active}
One external neighbour still active at the period boundary suffices to initiate a mark. The tree order then protects stations that have no such neighbour.

\begin{lemma}[Starting a mark]\label{lem:degree}
An active station with an active external predecessor at the start of its period is marked at that time.
\end{lemma}
\begin{proof}
Consider $\tau>2cD_{\max}L$, since earlier tests pass unconditionally. Choose the smallest scale $D$ such that at most $D$ external predecessors were active at the beginning of tick $\tau-2cDL$. The largest scale qualifies. If $D>1$, more than $D/2$ were active at $\tau-cDL$ by minimality, applied to $D/2$ (\fig{markwindow}).

The first half of the interval covers one complete cyclic shift of the list at $D$. Apply Lemma~\ref{lem:masks} to the external predecessors active at its start. All but at most $\floor{D/8}$ of the survivors at the midpoint were isolated in that half. They were active at their assigned rows, no new competitors joined and the mask silenced the receiving group. The station heard more than $D/2-D/8$ distinct senders. For $D=1$ the surviving predecessor had an isolating row since $\floor{D/8}=0$. Both cases pass the test.
\end{proof}
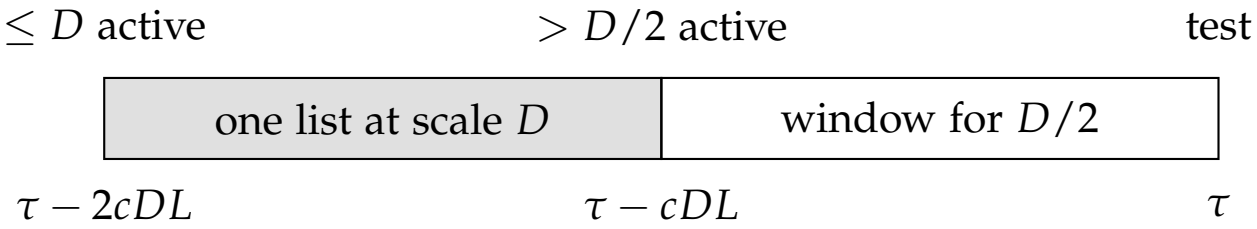
\begin{figure}[!htbp]\centering
\begin{tikzpicture}[x=.67cm,y=.94cm,font=\footnotesize]
\draw[fill=black!12] (0,0) rectangle (5.5,.57);
\draw (5.5,0) rectangle (11,.57);
\node at (2.75,.28) {one list at scale $D$};\node at (8.25,.28) {window for $D/2$};
\node at (0,-.33) {$\tau-2cDL$};\node at (5.5,-.33) {$\tau-cDL$};\node at (11,-.33) {$\tau$};
\node at (0,.93) {$\le D$ active};\node at (5.5,.93) {$>D/2$ active};\node at (11,.93) {test};
\end{tikzpicture}
\caption{Testing activity at a tree-period boundary. At the selected scale, at most $D$ external predecessors were active at the earlier boundary and more than $D/2$ survived to its midpoint (for $D>1$). Their isolation witnesses mark the exposed receiver.}\label{fig:markwindow}\end{figure}

\begin{lemma}[Persistence]\label{lem:persist}
If no station in any group of a quotient cycle records a return, every station of those groups stays active throughout the call.
\end{lemma}
\begin{proof}
Consider a first stop on that cycle, at $v$ in group $C$. It must be at the end of a tree period. At the start of this period the incoming cycle arc had an active tail. Thus the set $X$ of heads in $C$ with active external predecessors was nonempty. Each started marked by Lemma~\ref{lem:degree}. No external station can interfere at a head outside $X$, since the active set shrinks. Every designated sender of $C$ remains active through the final tick. Lemma~\ref{lem:suffix} therefore gives an internal chronological walk carrying a mark to $v$ before its stop test, a contradiction.
\end{proof}

\subsection{A short backward trace}\label{sec:path}
When a test sets a mark, each of the $m$ distinct external senders heard in its window gives one possible step back in time. Since $m\ge D/4$, the window spans $2cDL\le8cmL$ ticks. To bound the total length of the windows we need one path with small \emph{sum of outdegrees}. We account for internal relays separately.

Why does the choice of path matter? On vertices $1,\ldots,n$, direct every edge of the complete graph towards its larger endpoint and label it by that endpoint. No path repeats a label. Yet $1,2,\ldots,n$ has total outdegree $(n-1)+\cdots+1=\binom n2$, whereas $1\to n$ costs only $n-1$. The proof uses weights to choose a path and intervals to bound its cost.

\begin{lemma}[A path with bounded total outdegree]\label{lem:choicepath}
Let a directed acyclic graph have $M\ge1$ vertices and edges labelled from a set of size $n$. At each vertex the outgoing labels are distinct. No directed path uses a label twice. From any specified vertex there is a path $P$ to a sink satisfying
\[
                     \sum_{u\in P} d^+(u)\le 2n(1+\log_2 M).
\]
\end{lemma}
\begin{proof}
Give every reachable vertex weight one. At the current vertex $u$ with outdegree $d>0$, call $w$ restricted if at most $d/2$ of the outgoing edges lead to vertices from which $w$ can be reached, allowing a path of length zero. For each proposed move discard vertices no longer reachable, and double the weights of surviving restricted vertices. Averaged over all $d$ moves, no vertex increases its contribution to the total. Choose a move whose total does not increase. Continue to a sink. Each vertex subsequently visited survived every preceding move, so it was restricted at most $\log_2 M$ times.

Let $F(u)$ be the union of the sets of edge labels occurring on paths starting at $u$. For each $u$ on the selected path form the interval
\[
                [\,|F(u)|-d^+(u)/2,\ |F(u)|\,]\subseteq[0,n].
\]
At any point covered by the intervals let $w$ be the last covering vertex on the path. If an earlier $u$ covers the same point, then $F(w)\subseteq F(u)$ and $|F(u)\setminus F(w)|\le d^+(u)/2$. Any edge leaving $u$ that can lead to $w$ has its label outside $F(w)$, since otherwise we could extend the path from $w$ to repeat that label. The outgoing labels at $u$ are distinct. Hence $w$ was restricted at $u$. It follows that every point is covered at most $1+\log_2 M$ times. Summing interval lengths proves the claim.
\end{proof}

\subsection{Why activity must end}\label{sec:extinction}
To apply Lemma~\ref{lem:choicepath}, we must show that no path uses a sender twice. A station can be active at many different ticks. Yet the keys carried with a mark prevent a backward path from visiting even the same group twice.

\begin{lemma}[Deadline]\label{lem:extinct}
No station remains active at the end of tick $T$.
\end{lemma}
\begin{proof}
Suppose a station is still active. Make a vertex $(v,t)$ for every station active at entry to tick $t$, including the boundary $T+1$ immediately after the last tick and before any reset. There are at most $n(T+1)$ vertices. Draw edges backwards in time as follows.
\begin{enumerate}
\item In the group of $v$, of size $a$, take the last complete tree period before $t$. If there is none, make $(v,t)$ a sink. Otherwise $v$ had a mark at its end. Trace the mark along actual internal receptions to a station $w$ that started marked at the beginning $\tau$ of that period. This includes $w=v$ with no relays. We have $t-\tau\le4a$, allowing for the next incomplete period.
\item If $\tau\le2cD_{\max}L$, make $(v,t)$ a sink. Otherwise fix a scale $D$ witnessing the test at $w$. For each of the $m\ge D/4$ distinct external senders $z$ heard in this test, choose one such receipt at tick $h$ and draw an edge $(v,t)\to(z,h)$ labelled by $z$.
\end{enumerate}

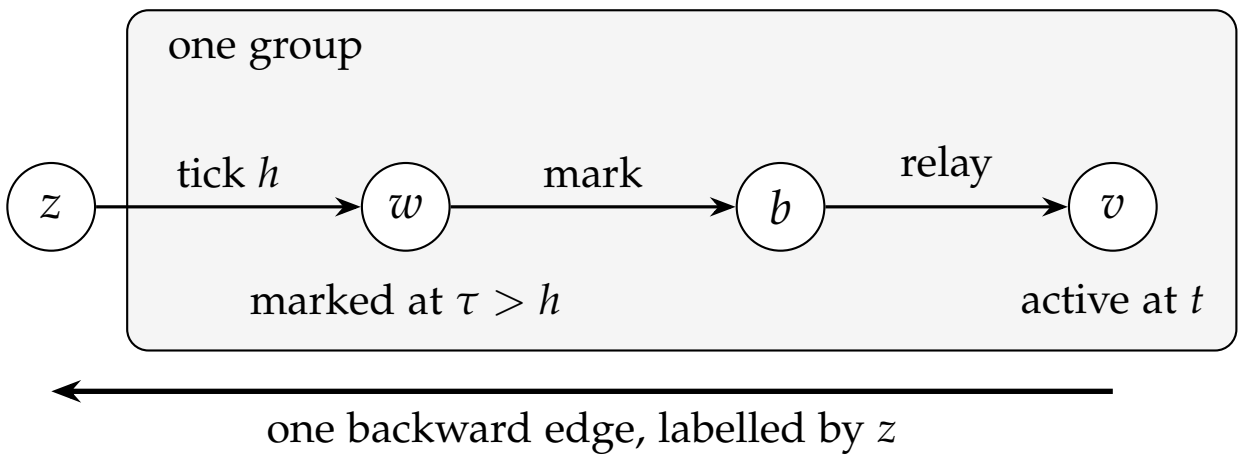
\begin{figure}[!htbp]
\centering
\begin{tikzpicture}[x=.67cm,font=\small]
\draw[rounded corners=4pt,fill=black!4] (.75,-.95) rectangle (11.7,1.30);
\node[lab,anchor=west] at (.97,1.01) {one group};
\node[v] (z) at (0,0) {$z$};
\node[v] (w) at (3.5,0) {$w$};
\node[v] (b) at (7.2,0) {$b$};
\node[v] (v) at (10.48,0) {$v$};
\draw[arr] (z)--node[above,lab] {tick $h$}(w);
\draw[arr] (w)--node[above,lab] {mark}(b);
\draw[arr] (b)--node[above,lab] {relay}(v);
\node[lab] at (3.5,-.61) {marked at $\tau>h$};
\node[lab] at (10.48,-.61) {active at $t$};
\draw[strong] (10.48,-1.22)--node[below,lab] {one backward edge, labelled by $z$} (0,-1.22);
\end{tikzpicture}
\caption{The external receipt at tick $h$ precedes the mark. Both internal relays of the mark carry the origin of $z$'s group. Reading the same events backwards gives one edge of the proof graph.}\label{fig:trace}
\end{figure}
Time decreases on every edge and the outgoing labels at a vertex are distinct. Write $C(z)$ for the group of $z$ and $B(z,h)$ for the origin keys held at tick entry. Every edge satisfies
\[
                  \{C(z)\}\cup B(z,h)\ \subseteq\ B(v,t).               \tag{2}\label{eq:origins}
\]
Indeed, the external packet gives these keys to $w$ at the end of tick $h<\tau$. Each internal relay of the mark uses a later tick than the receipt on which it depends, and carries all keys. The last receipt precedes $t$ (\fig{trace}). Keeping just one route per key preserves this inclusion.

Consider a backward path $(v_0,t_0),\ldots,(v_k,t_k)$. Put $C_i=C(v_i)$ and $B_i=B(v_i,t_i)$. Equation~\eqref{eq:origins} gives $\{C_{i+1}\}\cup B_{i+1}\subseteq B_i$ at each step. Hence for every $i<j$,
\[
              C_j\in B_{j-1}\subseteq B_i .
\]
If $C_i=C_j$, station $v_i$ would already hold its own group's key at entry to tick $t_i$. It would have stopped when it received that key. This contradicts the definition of a vertex of the backward graph.

Thus the groups on the path are distinct. In particular the edge labels $v_1,\ldots,v_k$ are distinct, as required by Lemma~\ref{lem:choicepath}. Moreover the groups are disjoint, so $\sum_{i=0}^k |C_i|\le n$, including the terminal group.

For a sink, $t-1\le4a+4cnL$ since $D_{\max}\le2n$. An edge from a vertex of outdegree $m$ decreases time by
\[
                    t-h\le4a+2cDL\le4a+8cmL .
\]
Apply Lemma~\ref{lem:choicepath} from the assumed active vertex at $T+1$ with the $n$ station labels as alphabet. Summing the decreases and the terminal bound along this path gives
\[
               T\le4n+4cnL+16cnL\bigl(1+\log(n(T+1))\bigr).
\]
But $T+1\le2^{18}nL^2$, so $\log(n(T+1))\le18+4L$. Dividing the right side by $cnL^2$ gives at most $4/(cL^2)+4/L+16(19/L+4)<256$ for $L\ge2$. This contradicts $T=256cnL^2$.
\end{proof}

\begin{proof}[Proof of Proposition~\ref{prop:detect}]
A missed cycle would remain active by Lemma~\ref{lem:persist}, contrary to Lemma~\ref{lem:extinct}. The first return stops its receiver for this call. Each tick has $|\mathcal D|+1\le L+1$ rounds, giving $O(nL^3)$ rounds.
\end{proof}

\section{Merging the certified arcs}\label{sec:merge}
Returns can overlap at many stations. For example, the cyclic orders $1,2,3,1$ and $1,4,5,1$ share station 1. Assigning that station exclusively to the first walk breaks the second. Once the tails have learnt the certified arcs, we can forget which walk supplied each one and build a single directed forest.

\begin{proposition}[Merger]\label{prop:merge}
Let $H$ be a spanning subgraph in which each weak component is strongly connected. If each station knows its outgoing neighbours in $H$, the stations can form one group per component in $O(NL^2)$ rounds. At most one station transmits in each round.
\end{proposition}

Initially each station is the root of its own tree. Each nonroot will know a parent to which it has an arc in $H$. We gather the outgoing lists at the roots, choose paths leaving the current trees and change parent pointers on some of these paths. We show that each phase at least halves the number of roots in unfinished components.

\subsection{Gathering with transferable slots}
A root does not yet know its tree's roster. The two tree orders of Section~\ref{sec:groups} are therefore unavailable. If we simply repeat a pass through the station labels, even immediate forwarding can cost nearly one pass per arc on a path with decreasing labels. We allow a child to transfer all its future slots to its parent.

\begin{algo}{Gathering in a directed forest}\label{alg:gather}
\item In a sweep each nonroot announces its parent in its own slot. Each station now knows its children. Only the addressed parent accepts a packet.
\item Reset slot ownership. Each station starts with its own slot and local record. A station is ready as soon as every child has reported. Leaves are ready immediately.
\item Run $L$ passes through $[N]$. A ready nonroot sends once, at the next slot it owns. It gives all its records and slots to its parent, then remains silent for this call. Transfers take effect in the next round. Roots only listen.
\end{algo}
\begin{figure}[!htbp]\centering
\begin{tikzpicture}[x=.98cm,font=\small]
\node[panel] at (3.9,1.18) {Path with decreasing labels};
\foreach \i/\x in {6/0,5/1.55,4/3.1,3/4.65,2/6.2,1/7.75}{\node[v] (v\i) at (\x,0) {\i};}
\foreach \u/\v in {6/5,5/4,4/3,3/2,2/1}{\draw[arr](v\u)--(v\v);}
\node[lab] at (7.75,-.51) {root};
\begin{scope}[yshift=-1.1cm]
\foreach \i in {1,...,6}{\node[lab] at (\i+.6,0) {\i};}
\node[lab,anchor=east] at (1.1,0) {Slot};
\foreach \r in {1,2,3}{\node[lab,anchor=east] at (1.1,-.66*\r) {Pass \r};\foreach \i in {1,...,6}{\draw[black!35] (\i+.17,-.66*\r-.28) rectangle (\i+1.03,-.66*\r+.28);}}
\foreach \r/\i/\lab in {1/6/{6\to5},2/5/{5\to4},2/6/{4\to3},3/3/{3\to2},3/4/{2\to1}}{
\fill[black!10] (\i+.17,-.66*\r-.28) rectangle (\i+1.03,-.66*\r+.28);
\node[font=\scriptsize] at (\i+.6,-.66*\r) {$\lab$};}


\end{scope}
\end{tikzpicture}
\caption{Transferring slots on a descending path. Grey cells are transmissions. In the second pass, station 4 receives the slots of 5 at position 5 and immediately uses the inherited slot 6. Station 2 similarly uses slot 4 in the third pass.}\label{fig:slots}
\end{figure}
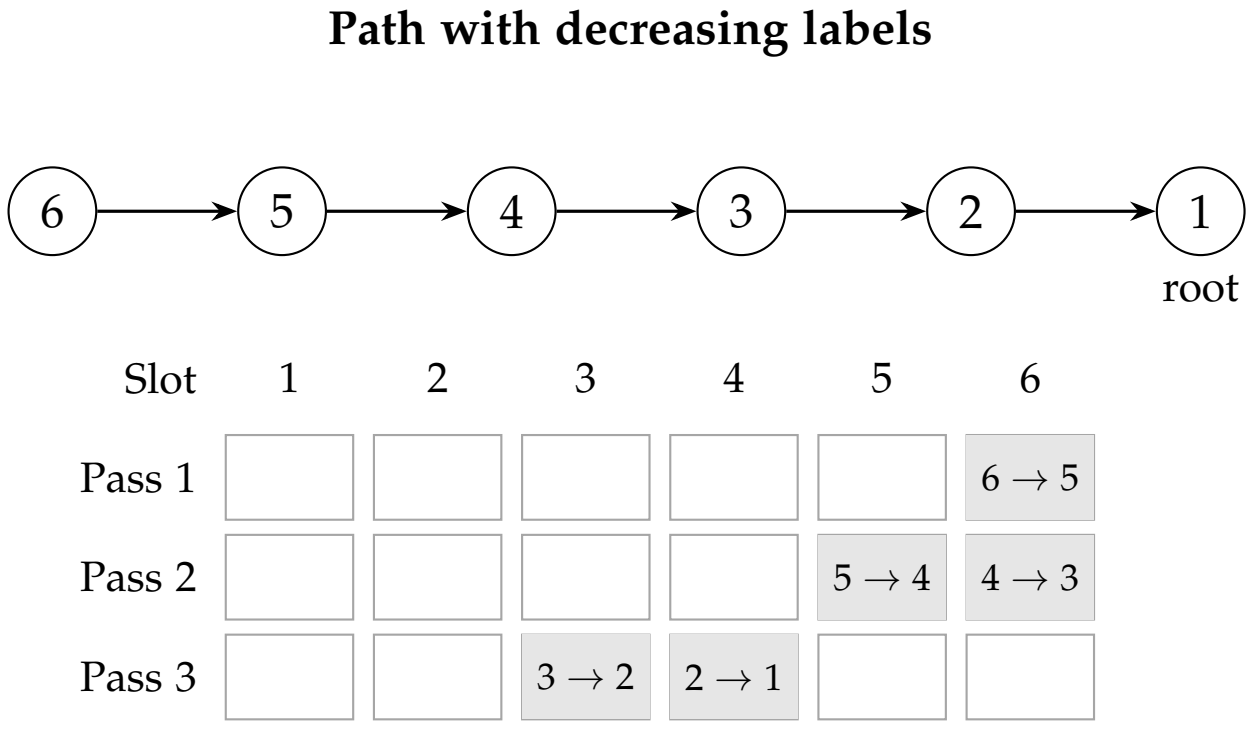
\begin{lemma}[Gathering]\label{lem:gather}
In $(L+1)N$ rounds each root obtains all the labelled records in its tree.
\end{lemma}
\begin{proof}
Each present slot has one owner, and absent labels have none. Each transfer is therefore the only transmission in its round and succeeds on the known parent arc. By induction from the leaves, the packet sent by a nonroot contains its whole subtree's records.

To prove the time bound, first let the passes continue indefinitely. Each nonroot eventually sends, by induction on height, since a ready station waits at most one pass. Starting at a root, repeatedly choose the child whose report was last to arrive. Read the resulting path from the leaf upwards. Every report on this path makes the next station ready at once.

At the start of an unfinished pass, the first unsent station on this path is ready. Suppose it owns $b$ slots. They stay with successive ready stations on the path. Each of their $b$ positions in this pass therefore forces a transmission unless the root finishes first. Every newly ready parent adds at least its own original slot, which it has not yet given away. The number of slots held by the ready station at least doubles in each unfinished pass (\fig{slots}). Since $2^L>n$, the root finishes within $L$ passes.
\end{proof}

\subsection{Paths leaving the trees}
A root needs to reach a vertex outside its own tree. It can do so without knowing the root at the other end or having a return path to itself.

\stage{Finding an exit}
Run Algorithm~\ref{alg:gather} with the outgoing lists in $H$. Given its roster $U$, root $r$ searches from itself for a shortest path
\[
          \begin{gathered}r=x_0\to x_1\to\cdots\to x_k,\\
          x_0,\ldots,x_{k-1}\in U,\quad x_k\notin U,\end{gathered}
\]
breaking ties lexicographically. All the required lists belong to $U$. If the search fails, the tree is the entire component, since otherwise strong connectivity gives a path up to its first exit. Such a root stays put in every subsequent phase and still takes part in the scheduled gathers.

\stage{Reaching the successor}
For each unfinished tree, the root of the tree containing $x_k$ is its \emph{successor}. A path is simple, so $k\le|U|$. Use the first $k$ positions of the sorted roster $U$ in one pass through $[N]$. The root sends the path, schedule and payload. Each internal recipient learns its forwarding time before that slot. The last recipient stores the payload. Packets distinguish forwarding and final delivery and identify the intended receiver. Different trees have disjoint positions. Every station listens unless explicitly scheduled.

Use two path passes, each followed by a gather on the unchanged forest to bring the payloads to the successor roots. The first payload is the sending root's label. The second is that label together with its list of predecessors in the successor graph, learnt from the first gather after the paths were used.

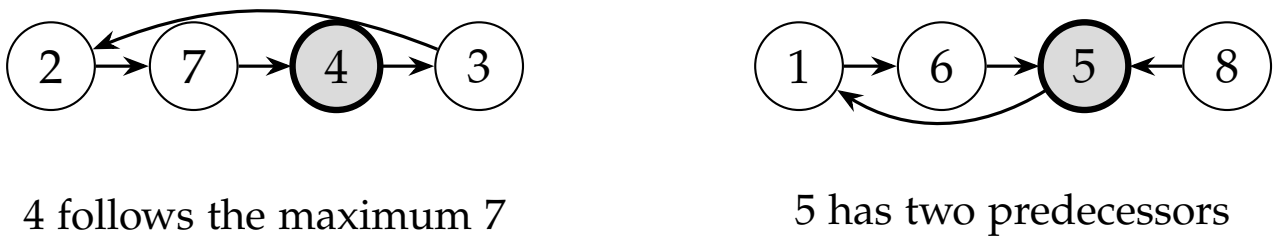
\begin{figure}[!htbp]\centering\begin{tikzpicture}[x=.651cm,y=1cm,dot/.style={v,font=\small},rt/.style={dot,very thick,fill=black!14},sub/.style={font=\footnotesize,align=center}]
\foreach \x/\id in {0/2,1.45/7,2.9/4,4.35/3,7.6/1,9.05/6,10.5/5,11.95/8}
\node[dot](v\id) at (\x,0){\id};
\node[rt] at (2.9,0){4};\node[rt] at (10.5,0){5};
\foreach \u/\v in {2/7,7/4,4/3,1/6,6/5,8/5}\draw[arr](v\u)--(v\v);
\draw[arr](v3) to[bend right=22] (v2);
\draw[arr](v5) to[bend left=32] (v1);
\node[sub] at (2.17,-.98) {4 follows the maximum 7};
\node[sub] at (9.77,-.98) {5 has two predecessors};
\end{tikzpicture}
\caption{Two applications of the local rule. On the left, 4 stays because $2<7>4$ and both 7 and 4 have exactly one predecessor. On the right, 5 has two predecessors, 6 and 8, so it stays.}\label{fig:stay}\end{figure}

\stage{Choosing the roots that stay}
An unfinished root $r$ stays exactly when one of the following holds.
\begin{enumerate}
\item It has at least two predecessors.
\item Its only predecessor $p$ has exactly one predecessor $q$, and $p>\max\{q,r\}$.
\end{enumerate}
Both tests are local after the two deliveries (\fig{stay}). All other unfinished roots move.

\begin{lemma}[Root contraction]\label{lem:roots}
Every successor cycle contains a staying root. At most half the unfinished roots stay.
\end{lemma}
\begin{proof}
If any root on a cycle has at least two predecessors, it stays. Otherwise every root on that cycle has exactly one predecessor. The successor of the largest label stays by the second rule, including on a two-cycle.

Every unfinished root has outdegree one. Hence the number with indegree zero equals the sum of $d-1$ over roots of indegree $d\ge2$. This pairs each stay under the first rule with a distinct moving root of indegree zero. For a stay under the second rule use its own predecessor $p$ as partner. This predecessor moves, since its only predecessor $q$ is smaller than $p$. The partners are distinct by outdegree one and have indegree one, so none was used for the first rule.
\end{proof}

\subsection{Changing parent pointers}
The choice of roots is made on an auxiliary graph. We must realise each move using only genuine directed arcs. In particular, an inward tree cannot be rerooted by simply reversing its pointers.

\begin{figure}[!htbp]\centering\begin{tikzpicture}[x=.83cm,y=.80cm,dot/.style={v,font=\small},rt/.style={dot,very thick,fill=black!14},sub/.style={font=\small,align=center}]
\foreach \off/\title in {0/Before,8/After}{
 \node[font=\small\bfseries] at (3,1.1-2.4*\off/8) {\title};
 \foreach \i/\lab in {0/1,1/3,2/4,3/6,4/5,5/2}{
 \node[dot] (v\off\i) at (1.18*\i,-2.4*\off/8) {\lab};}
 \draw[arr](v\off0)--(v\off1);
 \draw[arr](v\off4)--(v\off5);
 \node[rt] at (5.9,-2.4*\off/8) {2};
}
\node[rt] at (1.18,0) {3};
\draw[arr](v02)--(v01);\draw[arr](v03)--(v02);
\draw[arr,densely dashed](v03)--(v04);
\draw[arr,very thick](v81)--(v82);\draw[arr,very thick](v82)--(v83);
\draw[arr,very thick](v83)--(v84);
\node[lab,anchor=west] at (6.65,0) {Two trees\\roots 3 and 2};
\node[lab,anchor=west] at (6.65,-2.4) {Root 3 uses\\$3\to4\to6\to5$};
\end{tikzpicture}

\caption{The roots choose one another. Root 2 stays and root 3 moves along the bold arcs of $H$. The first two changes of direction use reverse arcs present in $H$. Station 1 keeps its parent 3.}\label{fig:rootpath}
\end{figure}
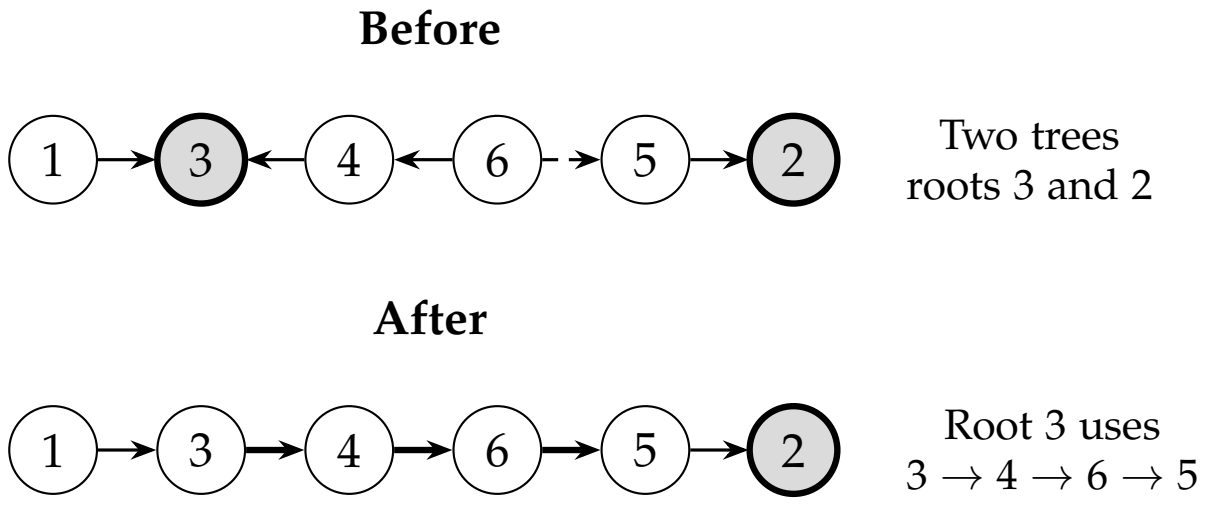

A moving root repeats its path pass with a commit instruction. Each sender $x_i$ on that path, including the old root, sets its new parent to $x_{i+1}$. The last recipient makes no change in response to this packet. It may receive a separate instruction from its own root. Changes take effect together at the end of the pass (\fig{rootpath}).

In a moving tree every old parent path reaches the chosen path at the latest at its old root. From this first intersection the new pointers lead into the successor tree. Following successor edges reaches a staying root by Lemma~\ref{lem:roots}. Hence there is no pointer cycle. The new forest uses only arcs of $H$ and never crosses component boundaries.

\begin{algo}{Merging the components of $H$}\label{alg:merge}
\item Start with all stations as roots. Repeat the following phase $L$ times.
\begin{enumerate}[label=(\alph*)]
\item Gather outgoing lists and find exit paths.
\item Send root labels along the paths and gather. Send predecessor lists along the same paths and gather again, without changing the forest.
\item Apply the two rules. Commit the paths of the moving roots in one pass.
\end{enumerate}
\item Gather the outgoing lists and parent pointers once more. Each root distributes its roster and both directed spanning trees in one pass.
\end{algo}

\begin{proof}[Proof of Proposition~\ref{prop:merge}]
Each phase leaves at most half as many roots in unfinished components, by Lemma~\ref{lem:roots}. Thus $L$ phases suffice. Every gather starts afresh. A station off a chosen path only needs to know its immediate parent, even if the root changed.

The final gather gives each root the entire subgraph of $H$ in its component, including the inward tree. Select an outward tree and use the sorted component positions in parent-before-child order, once per outward tree arc. Each packet carries the roster, both trees, the schedule and the intended child's label. Until instructed every nonroot listens. The first sender is the root, and each other sender receives the instructions before its first turn. This distributes the description without assuming that nonroots know the component positions in advance.

With three gathers and three path passes per phase, followed by a gather and a pass, the padded cost is
\[
                  N\bigl[L(3L+6)+L+2\bigr]=N(3L^2+7L+2).
\]
Disjoint slot ownership ensures a single sender at most in every round.
\end{proof}

\section{Correctness and round complexity}\label{sec:cost}
We can now run each iteration using only the information available to its participants. The duration of each call is fixed before the stations learn any arcs. In particular no station has to recognise the last component by a local termination test.

\begin{proof}[Proof of Theorem~\ref{thm:main}]
The first sweep reveals every incoming list. At $s=1$ the invariant $\mathcal I_s$ holds. Proposition~\ref{prop:dag} applies to the small groups by this invariant. Lemma~\ref{lem:regions} supplies the working groups and their trees. Proposition~\ref{prop:detect} applies to their induced graph, which need not be strongly connected. Lemma~\ref{lem:cert} supplies exactly the outgoing lists needed by Proposition~\ref{prop:merge}. Lemma~\ref{lem:double} now gives $\mathcal I_{2s}$.

After $\ceil{\log n}$ iterations, $s\ge n$. A quotient cycle would require a group of size at least $n$ and at least one further nonempty group. Hence the quotient is acyclic. It is also strongly connected, since every physical path projects to a quotient walk. It has one vertex. The last exchange gives all stations the original messages and all incoming lists, which specify every arc.

\stage{The four logarithmic factors}
Counting a replay at the cost of the original call, an iteration uses four acyclic deliveries, two detector runs, one merger and $O(N)$ other rounds. In a delivery, $O(L)$ extensions each use $O(L)$ blocks of $O(L)$ scans, at $O(N)$ rounds per scan. Detection uses $O(nL^2)$ ticks of $O(L)$ rounds each. The merger takes $O(NL^2)$ rounds. Thus for $N=O(n)$ one iteration costs $O(n\log^3 n)$ rounds. The $\ceil{\log_2 n}$ iterations supply the fourth logarithmic factor.

\stage{The common deadline}
Let $e$ be the number of extensions in Algorithm~\ref{alg:deliver}, determined by $n$. Delivery, detection and merger have respective lengths
\[
\begin{aligned}
 A &=N\bigl[29+e(5+6L+4KL^2)\bigr],\\
 B &=(|\mathcal D|+1)T,\\
 M &=N(3L^2+7L+2).
\end{aligned}
\]
Region discovery adds three replays of delivery and $8N$ rounds. Certification adds a $2N$-round exchange and one replay of detection. The initial sweep costs $N$ rounds and the final exchange costs $2N$. All calls take their full lengths even for empty participating sets. All stations therefore halt at round
\[
 P=3N+\ceil{\log n}\bigl(4A+2B+M+10N\bigr).\qedhere
\]

\end{proof}

\stage{Local resources}
The probabilistic arguments fix public tables for all executions. Enumerating tables and tests one at a time requires $N^{O(1)}$ bits of workspace and at most $2^{N^{O(1)}}$ operations. All stations can perform this search independently before the first radio round. No random bits are used.

Let $P$ be the deadline and $b$ the total bit length of the labelled messages. A station stores at most $P$ decisions, and each route has at most $P$ hops, with one label pair, group pair and time per hop. Each call needs at most one input per source, one route per origin group during detection, one saved return per recording station and one flag per region and source. Only exposed sets actually encountered need counters, at most $P$ per station. Group descriptions, arc lists and these records have polynomial length in $N$. Packets contain records and paths, with no recursive copies of earlier packets. Hence local storage and packet size are at most $N^{O(1)}+O(b)$ bits. There are at most $nP$ transmissions. Only the final exchange carries original messages, adding at most $2(n-1)b$ transmitted bits to the control data.

\subsection{Arbitrary directed graphs}
We used strong connectivity of $G$ only to deduce that the final quotient has one vertex. On a general digraph, every station can still learn the entire part of the network from which information can reach it.

\begin{corollary}[Delivery from all predecessors]\label{cor:anc}
Under the assumptions of Theorem~\ref{thm:main}, with $G$ now an arbitrary digraph, put
\[
             \mathrm{Anc}(v)=\{u\in V:u\reach v\}.
\]
In $O(n\log^4 n)$ deterministic rounds every station $v$ learns all labelled messages from $\mathrm{Anc}(v)$ and the labelled induced graph $G[\mathrm{Anc}(v)]$. The stations halt together. Each subsequent batch of messages can be delivered to the same destinations in $O(n\log^3 n)$ rounds.
\end{corollary}

\begin{proof}
Run the threshold iterations unchanged. The final quotient is acyclic. Each group is strongly connected, and distinct groups in the same strongly connected component would be mutually reachable in the quotient. Thus the groups are exactly the strongly connected components.

Replace the final exchange by one acyclic delivery on all groups, with each station contributing its labelled message and incoming list. By Proposition~\ref{prop:dag}, $v$ receives exactly the records from $\mathrm{Anc}(v)$, including its own. If $x\to u$ and $u\in \mathrm{Anc}(v)$, then $x\reach v$. Consequently the received lists contain every arc of $G[\mathrm{Anc}(v)]$ and no arc from outside it. The deadline is $P-2N+A$, with $P$ and $A$ as in the proof of Theorem~\ref{thm:main}. Replaying this last delivery on fresh messages takes $A$ rounds by Lemma~\ref{lem:replay}.
\end{proof}

In particular, any station reachable from every other station can gather all the messages. For strongly connected inputs the two known spanning trees suffice for each subsequent batch in $2n-2$ rounds~\cite[Corollary~7.2]{xn}.

\section{Conclusion}\label{sec:conclusion}
In a linear label range, a pass through all possible labels is cheap enough to repeat. Such a pass first reveals incoming arcs and later supplies slots that can be transferred along a forest. The main cost lies in discovering which stations to join. Both delivery through the acyclic quotient and finding returns cost $O(n\log^3 n)$ per threshold. Can these procedures share work between consecutive thresholds? Can the public tables be constructed in polynomial time? Finally, can the polylogarithmic overhead be retained when a pass through all labels itself costs more than $n\,\mathrm{polylog}\,n$ rounds?

\section*{AI use and acknowledgements}
\pdfbookmark[0]{AI use and acknowledgements}{ai}
The results arose from an extended dialogue between the author and several models of OpenAI's ChatGPT. ChatGPT and OpenAI Codex also assisted with proof review, small-instance checks, literature comparisons, diagrams and preparation of the manuscript. The author has checked all proofs and takes sole responsibility for the results and their presentation. The author gratefully acknowledges OpenAI for a grant of access to ChatGPT through the \emph{ChatGPT for Academic Researchers} programme.

\begingroup\footnotesize\raggedright\balance
\pdfbookmark[0]{References}{refs}
\let\prevlist\list
\renewcommand{\list}[2]{\prevlist{#1}{#2\setlength{\itemsep}{1.4pt}\setlength{\parsep}{0pt}}}

\endgroup
\end{document}